\documentclass[twocolumn,numberedappendix]{openjournal}

\usepackage{amsmath}
\usepackage{xcolor}
\usepackage{hyperref}
\hypersetup{
    unicode,
    colorlinks=true,
    linkcolor=linkcolor,
    citecolor=linkcolor,
    filecolor=linkcolor,
    urlcolor=linkcolor,
}
\definecolor{linkcolor}{rgb}{0.0,0.3,0.5}
\usepackage{orcidlink}
\newcommand{\target}{Gaia~J1310$-$5319}
\newcommand{\msun}{M_\odot}
\newcommand{\rsun}{R_\odot}
\newcommand{\kms}{\mathrm{km\,s^{-1}}}
\newcommand{\teff}{T_{\rm eff}}
\newcommand{\logg}{\log g}
\newcommand{\vsini}{v\sin i}
\newcommand{\heii}{He\,\textsc{ii}}
\newcommand{\hei}{He\,\textsc{i}}

\renewcommand{\apjl}{ApJL}%
\newcommand{\facilities}[1]{\par\vspace{2ex}\noindent\textit{Facilities:} #1\par}
\newcommand{\software}[1]{\par\vspace{1ex}\noindent\textit{Software:} #1\par}
\newcommand{\tblnotetext}[2]{\par\noindent\textsuperscript{#1}#2}
\newcommand{\tblcomments}[1]{\par\vspace{0.5ex}\noindent{\scshape Note}.---#1}
\newenvironment{tablenotes}{\par\vspace{0.5ex}\footnotesize\raggedright}{\par}

\AtBeginDocument{\renewcommand{\bibinfo}[2]{\unskip\unskip\unskip}}
\makeatletter
\let\oja@lastpage@putlabel\lastpage@putlabel
\def\lastpage@putlabel{\oja@lastpage@putlabel\global\let\lastpage@putlabel\relax}
\makeatother

\graphicspath{{./}{figures/}}

\shorttitle{A 36 minute accreting WD+sdO binary}
\shortauthors{Burdge \& Householder}

\begin{document}

\title{An Accreting 36 Minute White Dwarf--Hot Subdwarf Binary Discovered in a Periodicity Search of 1.64 Billion Gaia Photometric Time Series}

\author{Kevin B. Burdge\orcidlink{0000-0002-7226-836X}}
\email{kburdge@mit.edu}
\affiliation{Department of Physics, Massachusetts Institute of Technology, Cambridge, MA 02139, USA}
\affiliation{Kavli Institute for Astrophysics and Space Research, Massachusetts Institute of Technology, Cambridge, MA 02139, USA}

\author{Aaron Householder\orcidlink{0000-0002-5812-3236}}
\affiliation{Department of Earth, Atmospheric and Planetary Sciences, Massachusetts Institute of Technology, Cambridge, MA 02139, USA}
\affiliation{Kavli Institute for Astrophysics and Space Research, Massachusetts Institute of Technology, Cambridge, MA 02139, USA}

\begin{abstract}
The release of Gaia DR4 epoch photometry enables a systematic search for ultracompact binaries across both hemispheres. We performed a GPU-accelerated Lomb--Scargle search of the $G$-band photometry of 1.64 billion sources, systematically probing periods down to 2 minutes. One of the most prominent new signals among sub-hour sources with pronounced unequal alternate minima, a signature of binarity, is \target, a white dwarf accreting from a hot subdwarf (sdO) donor in a 36.4 minute orbit. Magellan/MIKE spectroscopy reveals a helium-enriched donor with $\teff\approx50{,}000$\,K and $K_1=449\pm11\,\kms$, and the Gaia light curve requires an accretion disk that eclipses the donor. The system resembles ZTF~J2130+4420, but hosts a hotter donor, likely a helium-burning star. Joint modeling of the spectrum and light curve, tied to the Roche geometry, yields $M_{\rm WD}=0.68\pm0.04\,\msun$ and $M_{\rm sdO}=0.46^{+0.05}_{-0.04}\,\msun$. Nearly 12 years of Gaia, ATLAS, and \emph{TESS} photometry reveal that the orbit is decaying at $\dot{P}=(-3.07\pm0.35)\times10^{-12}\,\mathrm{s\,s^{-1}}$, consistent with gravitational radiation alone. The search recovered 18 known ultracompact binaries, including 10 of 11 ZTF and ATLAS discoveries of this morphology, and no other new source of this kind is as conspicuous as \target. This suggests that synoptic surveys have revealed most eclipsing accreting white dwarf--hot subdwarf binaries brighter than $G\approx18$, whose strongly unequal minima mark a disk eclipse of the luminous donor and make them easy to identify among the many sinusoidal signals.
\end{abstract}


\maketitle

\section{Introduction}

In the past decade, large synoptic time-domain surveys have uncovered a significant number of ultracompact binaries through the detection of periodic variability in their light curves \citep[e.g.][]{2019Natur.571..528B,2020ApJ...905...32B,2020ApJ...905L...7B,2023ApJ...953L...1B,2024ApJ...977..262C,2025ApJ...987..206C,2026ApJ..1000..237C}. A new class of object discovered over the course of these surveys consists of white dwarfs (WDs) actively accreting from hot subdwarf donors \citep{2020ApJ...891...45K,2020ApJ...898L..25K,2020ApJ...905...32B}. The donors in these systems are helium-burning stars \citep{2016PASP..128h2001H} which were likely produced by a recent common envelope event that left them in an orbit of less than about two hours, short enough that gravitational radiation could bring them into contact with their companion WD before the helium-burning phase of their evolution ended. Had helium burning ended first, the donor would have thermally contracted into a white dwarf, and the system would have become a double white dwarf binary in which interaction is delayed until much shorter orbital periods \citep{2021ApJ...922..245B}.

These systems are of great interest, as they represent promising candidates for the progenitors of double-detonation Type Ia supernovae. The white dwarfs they host accrete at a relatively low rate compared to an interacting double white dwarf, as models of Roche-lobe-filling hot subdwarf donors transfer their residual hydrogen-rich envelope at $\sim10^{-10}$--$10^{-9}\,\msun\,\mathrm{yr^{-1}}$ for tens of Myr, and their helium at $\gtrsim10^{-8}\,\msun\,\mathrm{yr^{-1}}$ \citep{2021ApJ...922..245B}, and the two best-studied systems are modeled as transferring $\approx10^{-9}\,\msun\,\mathrm{yr^{-1}}$ \citep{2020ApJ...891...45K,2020ApJ...898L..25K}. At such rates the accreted helium does not burn steadily, allowing the white dwarf to accumulate a substantial ($\gtrsim0.1\,\msun$) helium shell \citep{2021ApJ...922..245B,2022ApJ...925L..12K}. A thermonuclear runaway in this shell can drive a shock into the carbon--oxygen core of the white dwarf, compressing it to sufficient density to trigger a second detonation which completely disrupts the accretor \citep{2011ApJ...734...38W,2014ApJ...785...61S,2017ApJ...845...97B,2019ApJ...873...84P,2022ApJ...925L..12K}. Additionally, because both white dwarfs and hot subdwarfs are dense, such systems fit into ultracompact orbits, and thus emit substantial millihertz gravitational radiation, in some cases detectable by the \emph{Laser Interferometer Space Antenna} \citep[\emph{LISA};][]{2017arXiv170200786A,2024ApJ...963..100K}.

Three of the most notable discoveries from the Zwicky Transient Facility (ZTF) were the 34 minute orbital period binary ZTF~J1946+3203 \citep{2020ApJ...905...32B}, the 39 minute orbital period binary ZTF~J2130+4420 \citep{2020ApJ...891...45K}, and the 56 minute orbital period binary ZTF~J2055+4651 \citep{2020ApJ...898L..25K}. All three exhibit light curves dominated by ellipsoidal variations, with two minima of markedly different depth per orbit due to a combination of gravity darkening and the eclipse of the hot subdwarf by an accretion disk. A fourth system, BLG723.31.34651, with a 63.9 minute orbital period, was found in OGLE photometry of the Galactic bulge and has recently been characterized as an eclipsing Roche-lobe-filling hot subdwarf whose donor is eclipsed by the accretion disk of a white dwarf companion \citep{2026OJAp....968409K}. In this work, we report the discovery of a fifth such system, \target, a bright ($G=16.1$) source uncovered in a systematic periodicity search of the epoch photometry released in Gaia Data Release 4 \citep[DR4;][]{2016A&A...595A...1G,2026arXiv261206191G}, which covered 1.64 billion sources. The largest systematic searches of time series for ultracompact binaries to date were built on ZTF \citep[e.g.][]{2020ApJ...905...32B}, which observes the sky north of a declination of about $-30^\circ$, whereas the searches of ATLAS and \emph{TESS} light curves targeted preselected catalogs of white dwarf candidates \citep{2025ApJ...987..206C,2026ApJ..1000..237C}. The Gaia epoch photometry represents a major step forward, as it allows a single systematic search of every source with sufficient epoch photometry in both hemispheres, and the angular resolution of Gaia allows the search to extend into crowded fields of the Galactic plane with significantly less impact from confusion noise in its $G$ photometry than seeing-limited ground-based surveys---such a search led to the discovery of \target. We characterize the system, and conclude that synoptic surveys have revealed most eclipsing accreting white dwarf--hot subdwarf binaries brighter than $G\approx18$, as the search primarily recovered systems already discovered by ZTF and ATLAS, and no other new sub-hour source with the strongly unequal minima of a disk eclipse of the donor is as conspicuous as \target\ (there are other sources with differential minima characteristic of ellipsoidal variations which may represent detached WD+subdwarf systems, but \target\ is the only obvious system in which an accretion disk is eclipsing the subdwarf donor). We also discuss why this southern-hemisphere system was not recovered by earlier searches.

\section{Periodicity search and discovery} \label{sec:discovery}

\subsection{Input data and periodogram} \label{subsec:search}

We searched the epoch photometry of Gaia DR4, which contains $1.22\times10^{11}$ transits of $2.75\times10^{9}$ sources. We search every source with at least 20 clean $G$-band transits, with no cut on apparent magnitude, color, or sky position. For each source, we discard transits with anomalously large uncertainties and bright outliers (Table~\ref{tab:cuts}). In order to preserve eclipses, we do not clip on the faint side.

We compute a floating-mean Lomb--Scargle periodogram \citep{1976Ap&SS..39..447L,1982ApJ...263..835S,2009A&A...496..577Z} of the $G$-band fluxes, with unit weights, using a custom GPU implementation. The frequency grid extends from $0.0020$ to $720$ cycles per day (periods longer than 2 minutes), and oversamples the 2005 day baseline by a factor of three, for a total of 4,331,652 trial frequencies per object. We mask the frequency windows contaminated by aliases of the Gaia scanning law. We rank the strongest peak with the statistic $S=-\frac{1}{2}(N-3)\ln(1-p)$, where $p$ is the normalized power and $N$ the number of transits, and with the ratio $R_{5}$ of $S$ to the mean $S$ of the next five peaks (the highest maxima of 0.02 cycle per day bins, excluding the harmonics of the strongest peak). We use both only to rank candidates, and do not interpret $S$ as a false-alarm probability. The search ran on GPUs of the MIT Engaging cluster.

The search was completed over the whole sky. In total, 1,638,453,466 sources were searched, in approximately 740 GPU hours of computation.

\subsection{Candidate selection} \label{subsec:selection}

The period search itself places no constraint on the best period, and simply selects the best peak within the entire searched frequency grid. For the initial vetting that found \target, we selected only sources whose strongest periodogram peak falls at a period of less than 30 minutes. Because the strongest peak of an ellipsoidal variable falls at half the orbital period, this selection includes binaries with orbital periods of up to 60 minutes. Table~\ref{tab:cuts} lists the cuts and the number of sources that survive each. We applied a uniformity criterion requiring that, at the best phase fold, points be relatively evenly spaced in phase, which removes periods at which the transits cluster in phase. The final vetting step additionally requires that the detection not depend on any single measurement. In total, 13,724 sources pass all cuts, of which 132 are in our catalog of DR4 white dwarf candidates. Of these candidates, we inspected by eye only those in the unequal-minima sample described below.

\begin{figure*}[tp!]
\centering
\includegraphics[width=\textwidth]{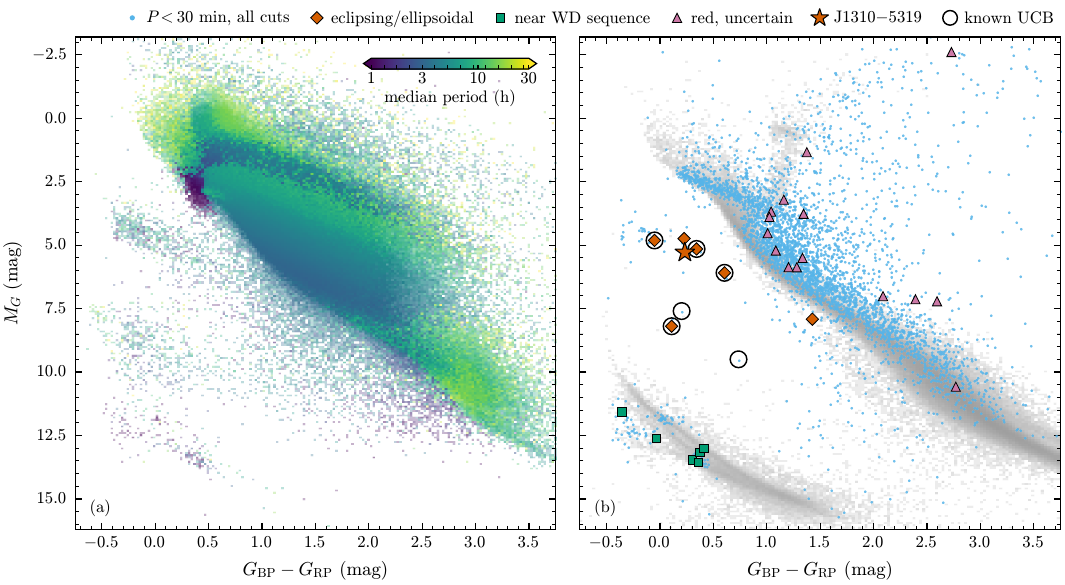}
\caption{Gaia DR4 color--magnitude diagrams of the periodicity search, using the observed (not dereddened) catalog photometry and parallax. Only sources with \texttt{parallax\_over\_error}\,$\geq5$ are shown. (a) The 597,602 sources with a measured color among the 2,099,004 high-significance detections ($S\geq30$ and $R_5\geq2.0$) at any period between about 2 minutes and 1.9 days, selected from all 1.64 billion searched sources after the uniformity criterion, the alias mask, and the requirement of the same strongest peak with the preliminary and final alias masks (Table~\ref{tab:cuts}). Each bin is colored by the median period of the strongest periodogram peak of its sources (for ellipsoidal and eclipsing binaries, half the orbital period), with an opacity that increases with the logarithm of the number of sources in the bin. (b) The 3,843 of the 13,724 sources with search periods below 30 minutes that pass all cuts of Table~\ref{tab:cuts} (blue points), over the 100\,pc sample of Figure~\ref{fig:cmd} (gray). Larger symbols mark the unequal-minima sample by visual class (Section~\ref{subsec:selection}): eclipsing/ellipsoidal (diamonds; 7 of the 10 are shown), near the white dwarf sequence (squares; 6 of 6), and red, of uncertain reality (triangles; 15 of 73). The star is \target. Circles mark known ultracompact binaries: ZTF~J2130+4420, ZTF~J2055+4651, ZTF~J2351+6305, and ATLAS~J1138$-$5139 in the unequal-minima sample, and ZTF~J0526+5934 and ZTF~J1813+4251 outside it.
\label{fig:searchcmd}}
\end{figure*}

To isolate Roche-lobe-filling binaries, we test each candidate for unequal alternate minima at twice the search period. We use two statistics, an $F$-test for the addition of the odd harmonics of the orbital frequency ($F_{\rm odd}$) and the significance of the difference in flux between the two minima ($z_{\rm oe}$), and calibrate both against a null distribution in which the difference between alternate minima has been erased (Appendix~\ref{app:uneq}). We sort the sources that pass into a stricter tier~A and a looser tier~B (Table~\ref{tab:cuts}). In total, 35 sources fall in tier~A, of which the null predicts 12.2 are false positives, and 54 in tier~B, of which it predicts 45.0. As in the rest of the selection, only the search period is required to be below 30 minutes, so that the sample includes orbital periods of up to 60 minutes, and most of the binaries that it contains, \target\ among them, have orbital periods between 30 and 60 minutes. We inspected the folded light curves of all 89 sources by eye and sorted them into three classes. The first, which we call eclipsing/ellipsoidal, contains 10 sources that we consider likely binaries with a strong modulation at twice the orbital frequency, due either to ellipsoidal variation or, as in AM~CVn systems, to a primary and a secondary eclipse. The second contains six sources that lie on or near the white dwarf sequence, many of which we suspect are rotating magnetic white dwarfs. The third contains the remaining 73 sources, mostly red, for which we cannot tell from the Gaia data whether the signal is real. Many of them lie above the main sequence. Spectroscopy is needed to classify the sources in all three classes, and follow-up photometry to confirm whether the sources in the red/uncertain class even represent real periodic modulations. Figure~\ref{fig:searchcmd} illustrates where they fall in the color--magnitude diagram.

\subsection{Recovery of known ultracompact binaries} \label{subsec:known}

We compared the candidates with a list of known ultracompact binaries in the literature. The search recovers 18 of them (Table~\ref{tab:known}), each at half its orbital period, with the exceptions noted in the table. Seven fall in the unequal-minima sample, including ZTF~J2130+4420 and ZTF~J2055+4651. The search also detects BLG723.31.34651 \citep{2026OJAp....968409K}, which is not on our list. Its strongest peak falls at 31.9 minutes, just outside the selection of Table~\ref{tab:cuts}, but the same unequal-minima test applied to sources with search periods of 30 to 60 minutes places it in tier A. A single-harmonic periodogram of sparse Gaia photometry is sensitive to quasi-sinusoidal light curves, and largely insensitive to the narrow eclipses of detached systems, which contribute little sinusoidal power. The most relevant available test of the sensitivity of the search to a source like \target\ is thus the recovery of known systems of its own class, namely those with ellipsoidal light curves and unequal alternate minima. Of the 48 systems on the list discovered by ZTF or ATLAS, we classify 11 as members of this class, on the basis of the light curves described in their discovery papers, and the search recovers 10 of them. The 11th, ZTF~J1707$-$1522, is a photometric candidate classified as an ellipsoidal variable by \citet{2023ApJS..264...39R}; however, despite its brightness ($G=15.4$), its Gaia photometry exhibits no significant power at the cataloged orbital frequency or at twice that frequency. This is a recovery test against a known sample rather than a measurement of the selection function, which is beyond the scope of this work. Of the 34 ZTF and ATLAS systems that are not recovered, apart from ZTF~J1707$-$1522, eight are eclipse-dominated detached double white dwarfs and 25 are accreting systems, and 16 are fainter than $G=20$. Thirty-two have $S<20$ at both the orbital frequency and twice the orbital frequency, and the other two have too few clean transits to have been searched.

\begin{table*}[tp!]
\caption{Known ultracompact binaries recovered by the search \label{tab:known}}
\centering
\footnotesize
\begin{tabular}{lrrrcl}
\hline\hline
\multicolumn{1}{c}{Name} & \multicolumn{1}{c}{$P_{\rm orb}$} & \multicolumn{1}{c}{$S$} & \multicolumn{1}{c}{$R_5$} & \multicolumn{1}{c}{Tier} & \multicolumn{1}{c}{Reference} \\ & \multicolumn{1}{c}{(min)} & & & & \\
\hline
ATLAS~J1013$-$4516 & 8.560 & 31.8 & 1.98 & A & \citet{2026ApJ..1000..237C} \\
ZTF~J1858$-$2024\tablenotemark{a} & 8.681 & 21.5 & 1.49 & B & \citet{2024ApJ...977..262C} \\
V407~Vul\tablenotemark{c} & 9.490 & 70.6 & 3.56 & \nodata & \citet{1996AandA...307..459M,1998MNRAS.293L..57C} \\
SDSS~J0651+2844\tablenotemark{a} & 12.753 & 24.8 & 1.61 & B & \citet{2011ApJ...737L..23B} \\
ZTF~J0127+5258 & 13.711 & 34.6 & 1.68 & \nodata & \citet{2023ApJ...953L...1B} \\
ZTF~J0526+5934 & 20.506 & 97.0 & 4.26 & \nodata & \citet{2023ApJS..264...39R,2023ApJ...959..114K} \\
PTF~J0533+0209 & 20.566 & 48.5 & 2.91 & \nodata & \citet{2019ApJ...886L..12B} \\
ATLAS~J1138$-$5139 & 27.682 & 124.0 & 6.03 & A & \citet{2025ApJ...987..206C} \\
ZTF~J1946+3203 & 33.564 & 82.7 & 4.62 & \nodata & \citet{2020ApJ...905...32B} \\
ZTF~J0643+0318 & 36.913 & 65.2 & 2.63 & \nodata & \citet{2020ApJ...905...32B} \\
ZTF~J0640+1738 & 37.267 & 49.3 & 3.29 & \nodata & \citet{2020ApJ...905...32B} \\
ZTF~J2130+4420 & 39.340 & 85.5 & 4.32 & A & \citet{2020ApJ...891...45K} \\
ZTF~J2049+3351\tablenotemark{d} & 42.836 & 111.5 & 5.94 & \nodata & \citet{2023ApJ...950..141K} \\
ZTF~J2351+6305\tablenotemark{b} & 42.985 & 91.1 & 4.10 & A & \citet{2023ApJS..264...39R} \\
OW~J0741$-$2948 & 44.663 & 63.6 & 3.82 & \nodata & \citet{2017ApJ...851...28K} \\
ZTF~J1813+4251 & 51.161 & 52.7 & 3.18 & \nodata & \citet{2022Natur.610..467B} \\
ZTF~J2320+3750 & 55.247 & 33.0 & 1.99 & \nodata & \citet{2020ApJ...905...32B} \\
ZTF~J2055+4651 & 56.348 & 62.0 & 3.81 & A & \citet{2020ApJ...898L..25K} \\
\hline
\target & 36.435 & 77.3 & 3.64 & A & This work \\
\hline
\end{tabular}
\begin{tablenotes}
\tblnotetext{a}{Recovered as a candidate, but below the $S\geq30$ requirement of Table~\ref{tab:cuts}.}
\tblnotetext{b}{Photometric candidate; we are not aware of a spectroscopic confirmation.}
\tblnotetext{c}{Recovered at the orbital period rather than at half of it.}
\tblnotetext{d}{Recovered at a search period of 21.58 minutes, 0.75\% longer than half the cataloged orbital period.}
\tblcomments{The tier refers to the unequal-minima test of Section~\ref{subsec:selection}. The references are the discovery papers.}
\end{tablenotes}
\end{table*}

\subsection{\target} \label{subsec:j1310}

\begin{figure}[htp!]
\centering
\includegraphics[width=\columnwidth]{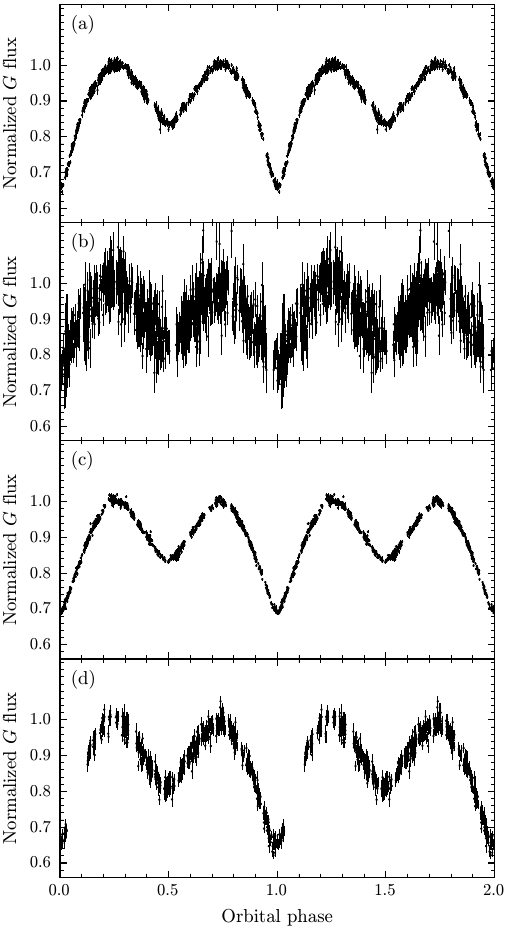}
\caption{Gaia DR4 per-CCD $G$ light curves of (a) \target\ (orbital period 36.4 minutes) and the three Roche-lobe-filling hot subdwarfs with accreting white dwarfs discovered by ZTF: (b) ZTF~J1946+3203 (33.6 minutes), (c) ZTF~J2130+4420 (39.3 minutes), and (d) ZTF~J2055+4651 (56.3 minutes), shown on the same flux scale. Each point is one 4.42\,s exposure on one CCD of the astrometric field, shown with its error bar (Appendix~\ref{app:ccd}). Each light curve is folded on its own period, with the deeper minimum at phase zero, and divided by the maximum of a four-harmonic fit. The data are repeated twice for clarity.
\label{fig:family}}
\end{figure}

\target\ (Gaia DR4 6068009304224118272) has 102 $G$-band transits in DR4, obtained between 2014 August 27 and 2020 January 6. Its periodogram peaks at a period of 18.218 minutes with $S=77.3$ and $R_5=3.64$, which ranks it 38th by $R_5$ among the 13,724 sources that pass all cuts. The peak falls at half of the 36.435 minute orbital period, as expected for a light curve dominated by ellipsoidal variations. The unequal-minima test returns $F_{\rm odd}=167$ and $z_{\rm oe}=13.6$, which places \target\ first of the 89 sources in the unequal-minima sample by $F_{\rm odd}$. The two minima of its folded light curve fall to 76\% and 92\% of the median flux, and the light curve strongly resembles those of the known Roche-lobe-filling WD+hot subdwarf systems (Figure~\ref{fig:family}). In that figure, and in the timing and light curve analyses below, we use the per-CCD $G$-band samples of DR4, each a 4.42\,s exposure \citep{2016A&A...595A...1G} on one of the nine CCDs of the astrometric field crossed during a Gaia field-of-view transit. We reject samples that DR4 flags as unreliable, clip outliers within each transit, and keep transits with at least five samples (Appendix~\ref{app:ccd}), which leaves 843 samples in 100 of the 102 transits.

The unequal-minima sample contains 81 other sources that are not on our list of known systems. All seven known systems in the sample fall in the eclipsing/ellipsoidal class, as does \target. The class contains only two sources that are not on our list of known systems, and we regard both as candidate ultracompact binaries: Gaia DR4 5405820768493457152 ($G=15.7$, $G_{\rm BP}-G_{\rm RP}=0.23$, $P_{\rm orb}=51.2$ minutes, tier~A), a hot subdwarf candidate of \citet{2019A&A...621A..38G}, and Gaia DR4 5327002960332742016 ($G=18.9$, $G_{\rm BP}-G_{\rm RP}=1.43$, $P_{\rm orb}=38.3$ minutes, tier~B). We suspect that most of the six sources near the white dwarf sequence are rotating magnetic white dwarfs, as two of them are known isolated magnetic white dwarfs whose published rotation periods equal or are close to our search periods \citep{2020ApJ...894...19R,2025ApJ...990...25M}. We have not tested the remaining 73 sources for an instrumental origin. Appendix~\ref{app:uneq} lists all of these sources.

\begin{figure}[htp!]
\centering
\includegraphics[width=\columnwidth]{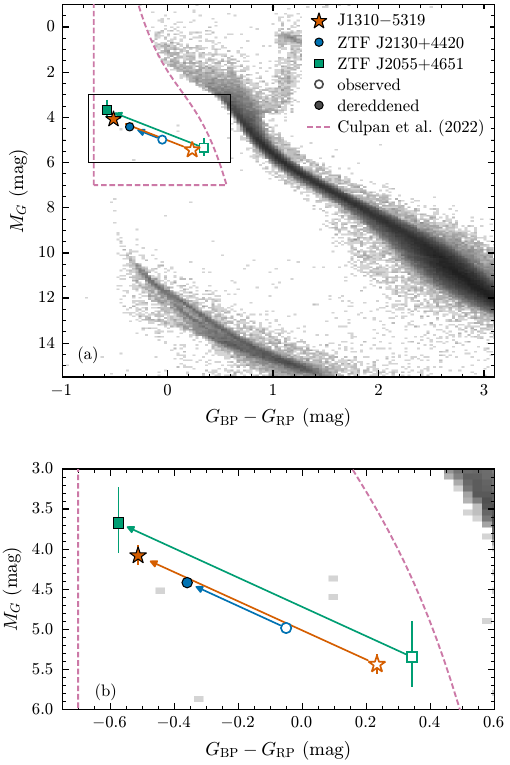}
\caption{Gaia DR4 color--magnitude diagram. (a) The gray scale is the logarithmic density of 222,192 stars within 100\,pc with high-quality astrometry and photometry. The rectangle marks the region enlarged in (b). \target\ is shown at its observed position (open star) and after correcting for $A_V=1.38$ (filled star). The arrow shows the effect of changing $A_V$ by $\pm0.10$. ZTF~J2130+4420 (circle) and ZTF~J2055+4651 (square) are likewise shown as observed (open) and dereddened (filled) with their published reddening \citep{2020ApJ...891...45K,2020ApJ...898L..25K}. For all three, $M_G$ uses the median distance derived as for \target, and the error bars span its 16th--84th percentiles. ZTF~J1946+3203 is omitted, as its parallax is significant at only 1.7$\sigma$. Dashed: the hot subluminous star selection region of \citet{2022A&A...662A..40C}.
\label{fig:cmd}}
\end{figure}

\begin{figure*}[tp!]
\centering
\includegraphics[width=\textwidth]{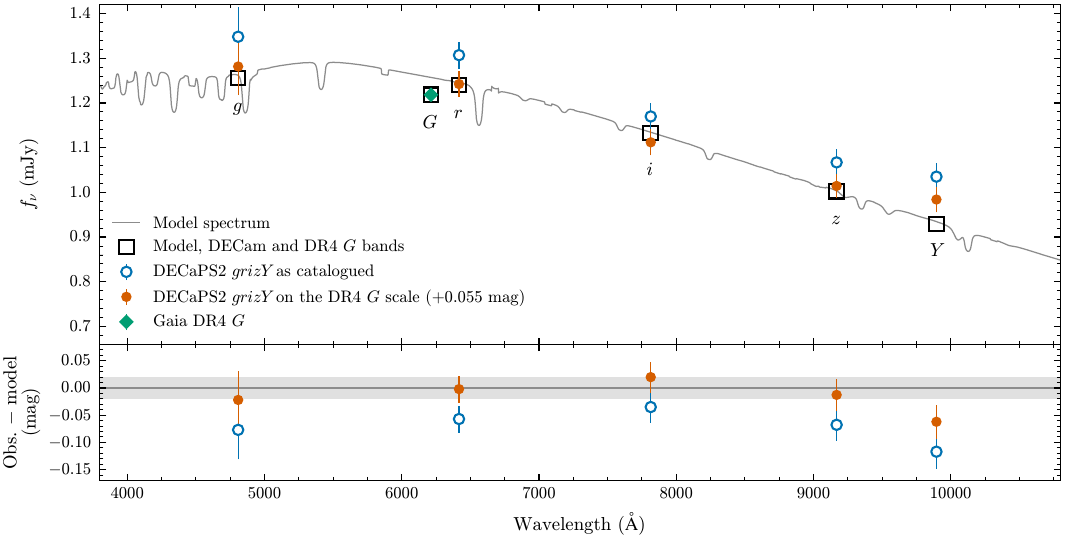}
\caption{DECaPS2 $grizY$ fluxes of \target, corrected to the out-of-eclipse level, both as catalogued (open blue circles) and placed on the Gaia DR4 flux scale (filled orange circles), compared with the TLUSTY model closest to the adopted atmospheric parameters (gray line), reddened by $A_V=1.38$ with $R_V=3.1$, including the 3.4\% of the light that does not come from the donor, and normalized to the out-of-eclipse Gaia DR4 flux in $G$ (diamond; $G=16.09$). Squares show the model averaged over each passband. To place DECaPS2 on the DR4 scale, all five bands are made fainter by 0.055\,mag, the median offset found for 115 isolated field stars (Section~\ref{subsec:params}). The shaded band in the lower panel shows the $\pm0.02$\,mag uncertainty of this correction, which is common to all bands. The lower panel shows the observed minus model magnitudes for both sets ($\chi^2=4.7$ for five bands on the DR4 scale). The error bars combine the statistical uncertainty, the uncertainty of the out-of-eclipse correction, and a floor of 0.02\,mag. Fitting the colors with the flux level left free yields $A_V=1.42\pm0.10$.
\label{fig:sed}}
\end{figure*}

\target\ lies at Galactic latitude $b=+9\fdg4$, behind substantial foreground dust. We correct its Gaia DR4 parallax of $0.674\pm0.030$\,mas for the tentative parallax bias tabulated in the archive \citep[$-0.055$\,mas;][]{2026arXiv261203167H}, inflate its uncertainty by a factor of 1.3, and add 0.010\,mas in quadrature, in order to account for the underestimated formal uncertainties and the systematics of the DR4 astrometry \citep{2026arXiv261203167H}. As no general prescription for these corrections is available, these are our own, conservative choices. This gives $0.729\pm0.041$\,mas and, with an exponentially decreasing space density prior of scale length 1.5\,kpc \citep{2015PASP..127..994B}, a distance of $d=1.38^{+0.08}_{-0.07}$\,kpc, which depends little on the prior. The main three-dimensional dust map of \citet{2024A&A...685A..82E} ends at 1.25\,kpc, short of the source, and so we use their lower-resolution reconstruction that extends to 2\,kpc, and adopt $A_V=1.38\pm0.10$. As a check that does not rely on a dust map, we fit the $grizY$ colors of the source in the second data release of the DECam Plane Survey \citep[DECaPS2;][]{2023ApJS..264...28S} with the adopted TLUSTY model spectrum of the donor (Section~\ref{sec:spectroscopy}), reddened by a \citet{1999PASP..111...63F} extinction law with $R_V=3.1$, and obtain $A_V=1.42$ (Figure~\ref{fig:sed}), which we quote with an uncertainty of $\pm0.10$ in order to allow for the choices made in the fit. The DECaPS-based three-dimensional map of \citet{2025ApJ...992...39Z} gives a lower value of $A_V=1.02\pm0.07$ at this distance; however, the sightline falls only $0\fdg56$ from the edge of that map, and the value is in tension with the observed colors of the source. After correcting for this extinction ($A_G=1.36$ and $E(G_{\rm BP}-G_{\rm RP})=0.75$), the source has an absolute magnitude of $M_{G,0}\approx4.0$ out of eclipse and a color of $(G_{\rm BP}-G_{\rm RP})_0=-0.51$, and falls among the single hot subdwarfs in the color--magnitude diagram, which have $G_{\rm BP}-G_{\rm RP}\lesssim0$ \citep{2019A&A...621A..38G}, whereas its observed color of $0.23$ is much redder (Figure~\ref{fig:cmd}). ZTF~J2130+4420 and ZTF~J2055+4651 likewise move into this region when corrected for their published reddening. Together with the shape of its light curve, the dereddened position of \target\ gave us strong confidence that it is in fact a Roche-lobe-filling hot subdwarf in a 36 minute orbit. We note that DECaPS2 resolves two faint, red field stars $2\farcs0$ from \target, with proper motions that differ from that of the target. Together they contribute between 4\% ($g$) and 21\% ($Y$) of the flux of \target, a point we return to in Section~\ref{subsec:lightcurve}.

\section{Timing and detection of orbital evolution} \label{sec:pdot}

\begin{figure}[htp!]
\centering
\includegraphics[width=\columnwidth]{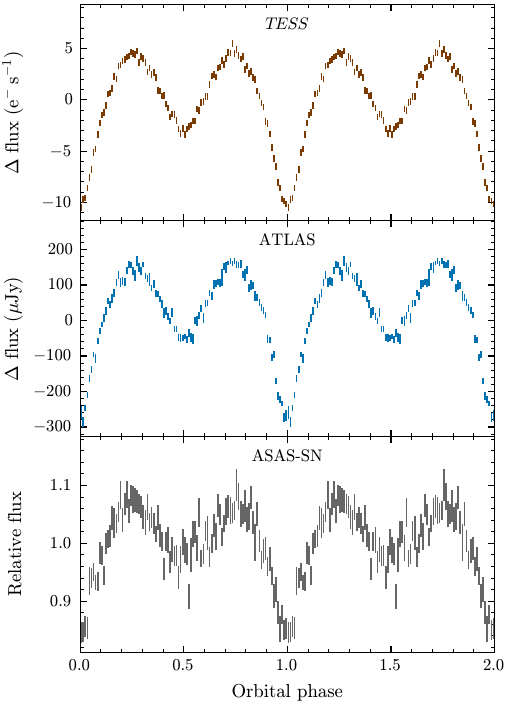}
\caption{Archival photometry of \target\ from \emph{TESS} (41,390 measurements), ATLAS (1,974), and ASAS-SN (5,687), from top to bottom, folded on the quadratic ephemeris of Equation~\ref{eq:ephem} and averaged in 100 phase bins. The \emph{TESS} fluxes have the median of each sector subtracted, the ATLAS difference fluxes in the $c$ and $o$ filters have the weighted mean of each combination of filter and site subtracted, and the ASAS-SN fluxes are divided by the weighted mean of each camera. Each bar is the inverse-variance-weighted mean flux of a bin and its standard error. Phase zero is the deeper minimum. The data are repeated twice for clarity.
\label{fig:folds}}
\end{figure}

After discovering the source, we retrieved archival photometry from the \emph{Transiting Exoplanet Survey Satellite} \citep[\emph{TESS};][]{2015JATIS...1a4003R}, the Asteroid Terrestrial-impact Last Alert System \citep[ATLAS;][]{2018PASP..130f4505T}, and the All-Sky Automated Survey for Supernovae \citep[ASAS-SN;][]{2014ApJ...788...48S,2017PASP..129j4502K}, and clearly recovered the signal in all three (Figure~\ref{fig:folds}). \emph{TESS} observed the source in Sector 64 (2023 April) and in Sectors 99--101 (2026 January--March). We extracted light curves from the 200\,s full-frame images of all four sectors, as longer integrations would smear over a significant fraction of the 36.4 minute orbit. Together, the Gaia, ATLAS, and \emph{TESS} data used in the timing analysis span nearly 12 years, from 2015 January to 2026 August, enabling a search for orbital evolution.

We placed all timestamps on the Barycentric Dynamical Time scale, and quote them as barycentric modified Julian dates (${\rm BMJD_{TDB}}={\rm BJD_{TDB}}-2400000.5$), and added 15\,s to the ATLAS timestamps, which mark the start of each 30\,s exposure. When we instead left the ATLAS offset as a free parameter, the fit yielded $17.4\pm2.2$\,s, confirming the correction.

\begin{figure}[htp!]
\centering
\includegraphics[width=\columnwidth]{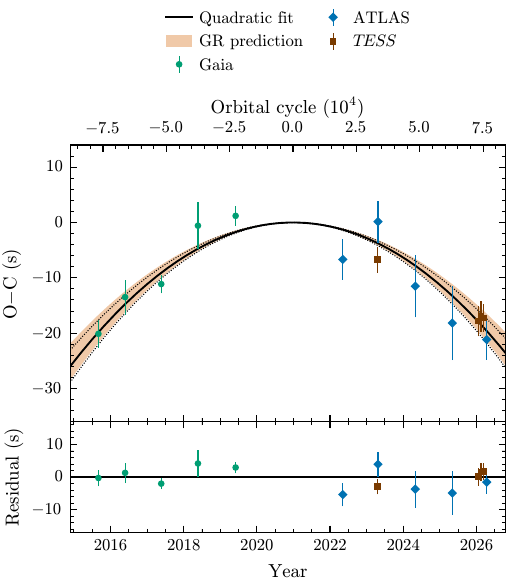}
\caption{Times of the deeper minimum of \target\ from Gaia (five yearly timings; green circles), ATLAS (five; blue diamonds), and \emph{TESS} (four; brown squares), relative to the linear ephemeris given by $T_0$ and $P$ of Equation~\ref{eq:ephem}. The upper axis gives the orbital cycle counted from $T_0$. The solid curve is the best-fit quadratic ephemeris, with $\dot{P}=(-3.07\pm0.35)\times10^{-12}\,\mathrm{s\,s^{-1}}$, and the dotted curves mark its $\pm1\sigma$ range. The shaded band is the 16th--84th percentile range of the decay expected from gravitational radiation alone for our adopted masses, $\dot{P}_{\rm GR}=(-3.0\pm0.4)\times10^{-12}\,\mathrm{s\,s^{-1}}$. The lower panel shows the residuals from the quadratic ephemeris. The ASAS-SN timings are consistent with the curve, but are neither fitted nor shown.
\label{fig:oc}}
\end{figure}

We modeled the light curve of each survey as a truncated Fourier series in orbital phase, and measured the time shift of this template with respect to a reference ephemeris independently in each calendar year of Gaia data, each \emph{TESS} sector, and each ATLAS observing season. For Gaia, we used the per-CCD $G$-band samples of Figure~\ref{fig:family}, accounting for the noise shared by the samples of one transit (Appendix~\ref{app:ccd}). Synthetic eclipses injected into the Gaia per-CCD data with known time shifts are recovered with biases of at most 1.2\,s. We excluded two Gaia years with fewer than five transits. This yields 14 timing measurements, which we illustrate in the observed-minus-computed (O$-$C) diagram of Figure~\ref{fig:oc}.

A constant period is a poor description of these timings ($\chi^2=98.77$ for 12 degrees of freedom), whereas a quadratic ephemeris yields $\chi^2=12.05$ for 11 degrees of freedom, and a period derivative of
\begin{equation}
\dot{P}=(-3.07\pm0.35)\times10^{-12}\ \mathrm{s\,s^{-1}},
\end{equation}
where we have scaled the uncertainty by $\sqrt{\chi^2_\nu}=1.047$. The period derivative is detected at a significance of $|\dot{P}|/\sigma_{\dot{P}}=8.9$. The times of the deeper minimum are given by
\begin{equation}
T_{\rm min}(E)=T_0+PE+\tfrac{1}{2}P\dot{P}E^2,
\label{eq:ephem}
\end{equation}
where $E$ is the cycle number counted from an epoch in the middle of the baseline, $T_0=59211.370995(16)\ {\rm BMJD_{TDB}}$, and $P=2186.116348(14)$\,s is the period at that epoch, with these uncertainties scaled in the same way. The characteristic decay timescale is $P/|\dot{P}|=22.5$\,Myr. We ultimately excluded the ASAS-SN data from the timing solution, as their signal-to-noise ratio is too low to contribute substantially, though including them yields $\dot{P}=(-3.10\pm0.33)\times10^{-12}\,\mathrm{s\,s^{-1}}$. Leaving the ATLAS time offset free, omitting the \emph{TESS} timings, or measuring the Gaia timings from the transit-level DR4 photometry instead of the per-CCD samples yields values between $-2.96$ and $-3.5\times10^{-12}\,\mathrm{s\,s^{-1}}$, all consistent with the adopted one (Table~\ref{tab:sens}).

\section{Spectroscopy, radial velocities, and atmospheric fits} \label{sec:spectroscopy}

\subsection{Observations and reduction}

On the night of 2026 December 6 (UT December 7; PI: S.~G.~Ridolfo), we obtained phase-resolved spectroscopy of \target\ using the Magellan Inamori Kyocera Echelle \citep[MIKE;][]{2003SPIE.4841.1694B} on the 6.5\,m Magellan Clay telescope at Las Campanas Observatory. We obtained 14 consecutive exposures in each of the blue and red arms, covering just over one orbit, with exposure times of 45--150\,s (2--7\% of the orbital period). We used the $1\farcs0\times5\arcsec$ slit with $2\times2$ binning and slow readout, which yields a line-spread function with a full width at half maximum of $10.5\,\kms$ in the blue arm and $12.6\,\kms$ in the red arm. The individual exposures are read-noise limited, with a signal-to-noise ratio of 1--5 per $4\,\kms$ pixel, and the rest-frame coadd reaches a signal-to-noise ratio of 62 (blue) and 49 (red) per $100\,\kms$.

We reduced the data with a custom pipeline, and checked it against an independent reduction with the Carnegie Python (CarPy) MIKE pipeline (Section~\ref{subsec:rv}). Spectra were extracted by fitting a Moffat profile along the slit together with a sky model. Because the sequence ran into twilight, the sky model consists of a scaled solar spectrum multiplied by the telluric transmission, with the geocoronal Balmer emission fitted separately. Injection tests show that leaving this emission untreated inflates the measured semi-amplitude by approximately $12\,\kms$. The wavelength solution was derived from ThAr arcs obtained on the same night, and its zero point was verified against sky and telluric lines to better than $1.5\,\kms$. The per-order response was derived from the spectrophotometric standard EG\,21, after shifting the white dwarf model to the observed velocity of the standard, as neglecting this shift imprints a stationary feature in every Balmer window that biases the semi-amplitude measured from the Balmer lines. We corrected the red arm for telluric absorption using the B6\,V star HD\,45796, observed on the following night, and use the corrected red-arm spectra only for the tests described in Sections~\ref{subsec:atmosphere} and \ref{subsec:rv}.

\begin{figure*}[tp!]
\centering
\includegraphics[width=\textwidth]{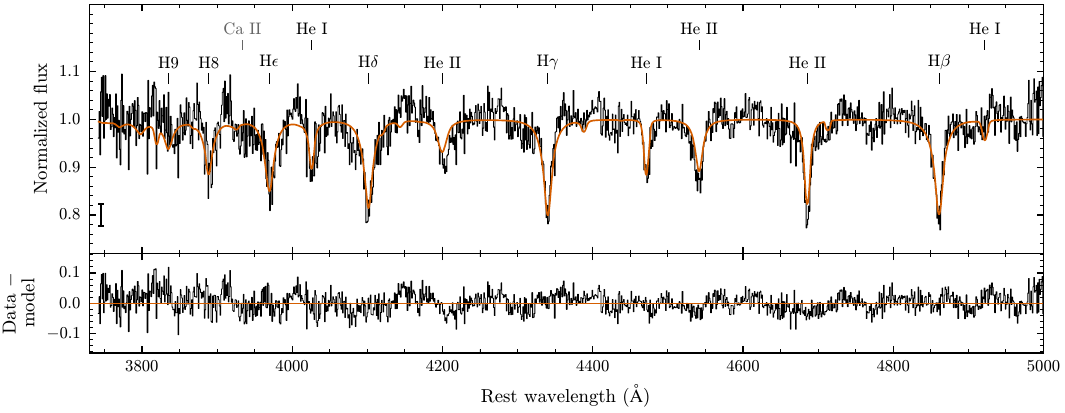}
\caption{Blue arm of the coadded MIKE spectrum of \target\ in the rest frame of the donor (black; 14 exposures, in 1\,\AA\ bins), with the best-fitting TLUSTY model of the stand-alone atmospheric fit of Section~\ref{subsec:atmosphere} (orange; the best fit of Figure~\ref{fig:lines}) and, beneath it, the data minus the model in units of the normalized flux. The spectrum is normalized to the continuum by the reduction, and the slow structure of a few percent in the residuals reflects this continuum placement, which does not affect the atmospheric fit, as it normalizes each window locally (Figure~\ref{fig:lines}). The bar at the left is the median $1\sigma$ uncertainty per bin. The labels give the principal species of each feature (blends are listed in Figure~\ref{fig:lines}), with interstellar Ca\,\textsc{ii} in gray. The fitted windows of the red arm appear in Figure~\ref{fig:lines}.
\label{fig:spectrum}}
\end{figure*}

\subsection{Atmospheric parameters} \label{subsec:atmosphere}

\begin{figure*}[tp!]
\centering
\includegraphics[width=\textwidth]{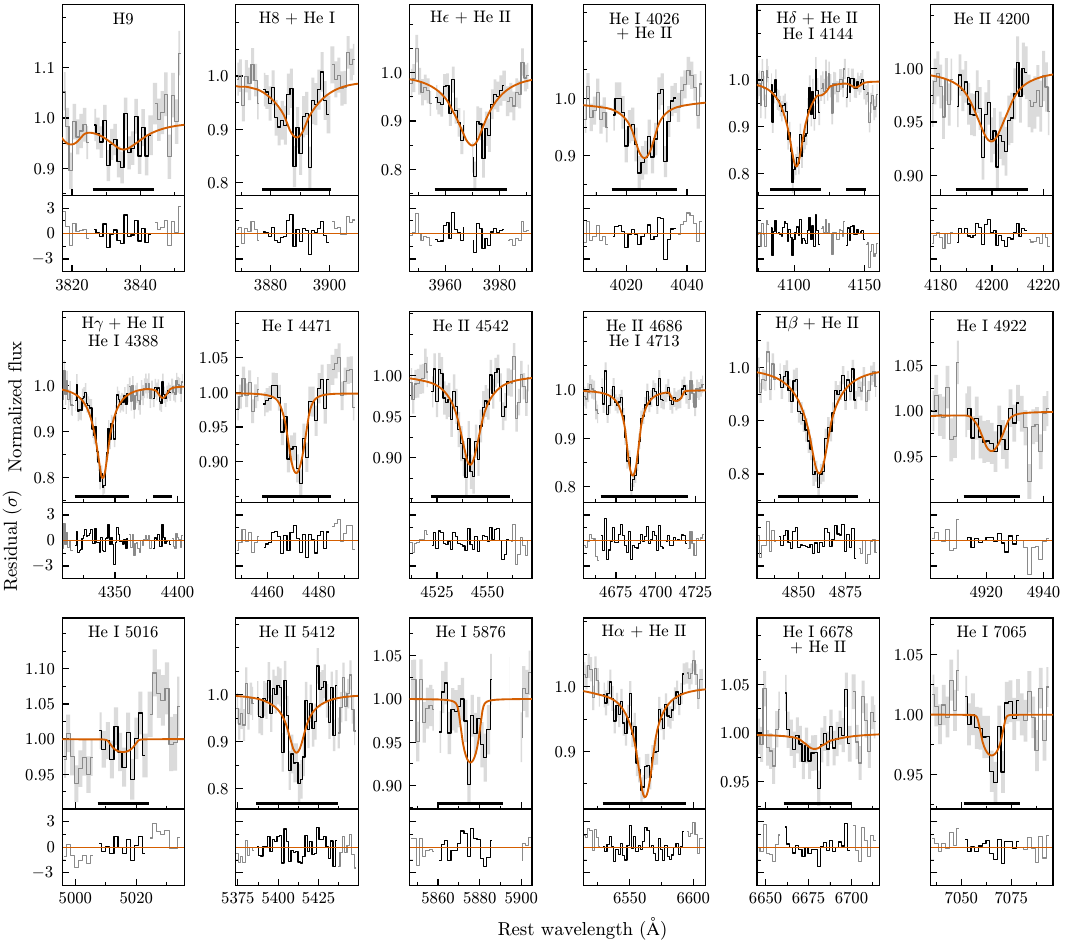}
\caption{The 21 spectral windows of the coadded MIKE spectrum of \target\ used in the atmospheric fit, with the best-fitting TLUSTY/SYNSPEC NLTE model of the stand-alone atmospheric fit (orange; best fit $\teff=49{,}904$\,K, $\logg=5.858$ with the Roche prior, $\log(n_{\rm He}/n_{\rm H})=-0.636$, and $\vsini=274.3\,\kms$), broadened by rotation (with a linear limb-darkening coefficient of 0.15), orbital smearing, and the instrumental line-spread function. Each panel shows the coadd in $80\,\kms$ bins (the fit used $20\,\kms$ bins) over the fitted window (black; marked by the thin black bar along the lower axis), extended by $700\,\kms$ on each side (gray; not fitted). The spectrum and the model are divided by the model continuum, and the data are also divided by the polynomial fitted jointly with the model inside each window and by a matched cubic outside it. The gray band marks $\pm1\sigma$, and the lower strips show the residuals in units of $\sigma$. The fit has $\chi^2=1992.1$ for 1960 pixels.
\label{fig:lines}}
\end{figure*}

The coadded spectrum reveals a hot subdwarf exhibiting broad hydrogen Balmer lines blended with the \heii\ Pickering series, together with \heii\ $\lambda\lambda$4200, 4542, 4686, 5412 and weaker \hei\ lines (Figures~\ref{fig:spectrum} and \ref{fig:lines}). We detect no metal lines, with $3\sigma$ limits on the line depth of 3--6\%. We initially measured radial velocities by fitting Gaussian profiles to the individual exposures, shifted and coadded the spectra into the rest frame of the donor, and fitted the coadd with models computed using the OpenWD code \citep{2026arXiv261200134E}. As it became clear that a star of this temperature requires non-local thermodynamic equilibrium (NLTE) model atmospheres computed at the appropriate surface gravity and helium abundance, we computed a dedicated grid of 150 NLTE hydrogen and helium model atmospheres and synthetic spectra with TLUSTY and SYNSPEC \citep{1995ApJ...439..875H,2017arXiv170601859H,2021arXiv210402829H}, spanning $\teff=40{,}000$--$60{,}000$\,K, $\logg=5.25$--$6.5$, and $\log(n_{\rm He}/n_{\rm H})=-1.0$ to $+0.5$. As an independent check, we computed an NLTE model with OpenWD \citep{2026arXiv261200134E}, which treats hydrogen and helium with restricted model atoms, at the parameters of one of our TLUSTY models. The two codes agree to 1--2\% in the continuum, but the Balmer lines and \heii\ $\lambda\lambda$4686, 5412 are 10--25\% stronger in the OpenWD model, and thus a fit with the OpenWD models would yield parameters that differ from ours by more than their statistical uncertainties. We adopt the TLUSTY models, and regard the difference as an indication of the systematic uncertainty of the model atmospheres.

We fit 21 spectral windows containing the Balmer, \heii, and \hei\ lines between 3800 and 7100\,\AA, broadening the models by rotation \citep[the rotational profile of a spherical star with a linear limb-darkening coefficient of 0.15;][]{2005oasp.book.....G}, by the orbital smearing accumulated over each exposure, and by the instrumental line-spread function, and fitting a low-order polynomial normalization in each window jointly with the model. We sampled the posterior with \texttt{emcee} \citep{2013PASP..125..306F}. With all parameters free (in this fit only, with a coefficient of 0.25), we find $\teff=50{,}200\pm1200$\,K, $\logg=5.63^{+0.14}_{-0.15}$, $\log(n_{\rm He}/n_{\rm H})=-0.49\pm0.17$, and $\vsini=292\pm19\,\kms$. However, the surface gravity of a Roche-lobe-filling star is tightly constrained by the orbital period, which fixes its mean density, leaving only a weak ($g\propto M^{1/3}$) dependence on mass, such that for the range of donor masses allowed by our analysis, $\logg=5.87\pm0.03$. Adopting this as a prior, we find
\begin{align}
\teff&=50{,}020^{+1240}_{-1190}\ \mathrm{K}, & \logg&=5.859^{+0.029}_{-0.030},\nonumber\\
\log\frac{n_{\rm He}}{n_{\rm H}}&=-0.63\pm0.13, & \vsini&=274\pm17\ \kms,
\end{align}
at a cost of only $\Delta\chi^2=+3.2$ relative to the unconstrained fit with the same limb darkening ($\chi^2=1989$ for 1960 pixels). The uncertainties are statistical, and are conditional on the prior on $\logg$. The joint fit of the spectrum and the light curve in Section~\ref{subsec:params}, which replaces this prior with the Roche geometry itself, yields consistent values, and we adopt those (Table~\ref{tab:params}). Across 15 alternative choices of continuum normalization and coadd, the best-fit values span $\teff=48{,}900$--$50{,}800$\,K and $\vsini=256$--$293\,\kms$. Fitting the hydrogen, \hei, and \heii\ windows separately yields $\teff=48{,}000$, $46{,}100$, and $45{,}000$\,K, respectively, with the helium abundance of the \hei\ fit at the edge of the grid. These differences between the line groups exceed the statistical uncertainties and are not included in them (Table~\ref{tab:sens}). The adopted model also does not reproduce all of the lines in the red arm (Figure~\ref{fig:lines}), where \heii\ $\lambda5412$ and the blend of \hei\ $\lambda6678$ and \heii\ $\lambda6683$ are stronger than in the model, and \hei\ $\lambda5876$ and the blend of H$\alpha$ and \heii\ $\lambda6560$ are weaker. Telluric absorption does not cause these mismatches. The red-arm coadd also shows continuum structure in excess of the noise, the origin of which we have not identified. The inferred rotational velocity is correlated with the surface gravity, decreasing by approximately $8\,\kms$ per 0.1\,dex, and thus the Roche constraint on $\logg$ directly affects the inferred $\vsini$. Our models include only hydrogen and helium, and we have not assessed the effect of metal line blanketing on the inferred temperature. The donor is thus a helium-enriched sdO star, approximately 8000\,K hotter than the donor in ZTF~J2130+4420 \citep{2020ApJ...891...45K}.

For synchronous rotation, a spherical star of radius $R$ would have $\vsini=2\pi R\sin i/P$. However, the donor fills its Roche lobe, and its distorted, gravity-darkened surface broadens the lines differently from a sphere. We calibrated this effect with synthetic spectra of a Roche-lobe-filling donor, in which each element of the Roche surface is assigned the specific intensities of a TLUSTY/SYNSPEC model at its local temperature and surface gravity, and which include the occultation of the donor by the disk and the phase coverage of each exposure. Fitting these spectra with the spherical rotational profile and the procedure above shows that the spherical profile overestimates $2\pi R_{\rm vol}\sin i/P$, where $R_{\rm vol}$ is the volume-equivalent radius of the Roche lobe, by $3.3\pm1.2\%$ at the mass ratio and inclination of our solution, where the uncertainty covers the variants of the synthesis that we tested. The measured $\vsini$ therefore corresponds to a volume-equivalent $\vsini=265\pm17\,\kms$, and to $R_{\rm vol}=0.135\pm0.008\,\rsun$ for the inclination of Section~\ref{subsec:lightcurve}. The synthesis also shows that a fit with a single atmosphere, as used both here and in the joint fit of Section~\ref{subsec:params}, underestimates $\teff$ by 530--660\,K and $\log(n_{\rm He}/n_{\rm H})$ by 0.04--0.045 relative to a synthesis with the local temperature and surface gravity of each surface element. Both biases are within the statistical uncertainties, and we do not correct for them. The synthesis does not include dilution of the lines by the light of the disk and the white dwarf, irradiation, or departures from synchronous rotation.

\subsection{Radial velocities} \label{subsec:rv}

\begin{figure}[htp!]
\centering
\includegraphics[width=\columnwidth]{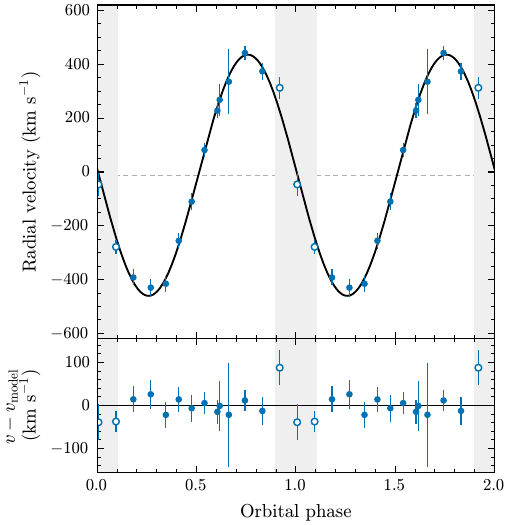}
\caption{Radial velocities of the donor in \target\ measured from the 14 exposures in the blue arm of MIKE, plotted at the phase of mid-exposure, with the best-fit circular orbit to the velocities shown ($K_1=448\,\kms$, $\gamma=-12\,\kms$; the adopted $K_1=449\pm11\,\kms$ includes the template correction described in the text). The curve is the instantaneous orbital velocity, whereas the residuals in the lower panel are computed against the model averaged over each exposure. The shading marks the phases at which the disk covers part of the donor (0.895--1.105), and open symbols mark the three exposures that overlap this interval, which are included in the fit. The dashed line is the systemic velocity. The error bars on the individual velocities are the larger of the scaled formal error and a jackknife over spectral segments. The data are repeated twice for clarity.
\label{fig:rv}}
\end{figure}

Using the best-fit TLUSTY model as a template, we performed a final iteration of the radial velocity measurement. We fit the template to all pixels of the blue arm in each exposure, allowing a linear continuum in each spectral chunk, and fit the 14 exposures jointly for a circular orbit, $V(\phi)=\gamma-K_1\sin[2\pi(\phi-\phi_0)]$, where phase zero is the time of the deeper photometric minimum according to the ephemeris of Equation~\ref{eq:ephem}. Because each exposure spans up to 7\% of the orbit, the model in each exposure is the template averaged over the velocities spanned by the exposure. The formal uncertainties underestimate the true errors, and we instead quote uncertainties from a jackknife over exposures, which agree with a bootstrap over exposures. We find
\begin{align}
K_1&=448.2\pm11.2\ \kms,\nonumber\\
\gamma&=-12\pm10\ \kms,\\
\phi_0&=+0.0086\pm0.0055\nonumber
\end{align}
(Figure~\ref{fig:rv}). The donor reaches maximum redshift at phase 0.75, and is therefore behind its companion at the deeper minimum. Injecting synthetic orbits into the data recovers the input semi-amplitude to within $0.3\pm1.1\,\kms$, with a scatter of $11\,\kms$ that matches the jackknife uncertainty. The result is insensitive to the template, as the earlier OpenWD-based template yields $K_1=445.9\pm13.3\,\kms$, and the template computed at the Roche-constrained surface gravity ($\logg=5.9$) raises $K_1$ by $0.8\pm1.4\,\kms$, leading us to adopt
\begin{equation}
K_1=449\pm11\ \kms .
\end{equation}
The synthetic exposures of Section~\ref{subsec:atmosphere} show that the offset between the light center of the Roche-distorted, gravity-darkened donor and its center of mass lowers the measured $K_1$ by only $0.3\,\kms$ (Table~\ref{tab:sens}), and we do not correct for it.

We examined several subsets of the data (Table~\ref{tab:sens}). Three exposures overlap the eclipse of the donor by the disk (phases 0.90--0.10), where the partial occultation of a rapidly rotating star distorts the line profiles \citep[as seen in ZTF~J2130+4420;][]{2020ApJ...891...45K}, and excluding them yields $K_1=442.6\pm9.9\,\kms$. Fitting the Balmer, \heii, and \hei\ lines separately yields $446\pm11$, $455\pm20$, and $426\pm13\,\kms$, respectively. The difference between the \hei\ and \heii\ lines is $1.8\sigma$ and is not significant. An independent reduction with the CarPy MIKE pipeline gives $K_1=439\pm20\,\kms$ from the blue arm, consistent with our value. The red arm, which contains far fewer strong lines, yields a lower and much less certain semi-amplitude ($373$--$414\,\kms$ with jackknife uncertainties of $54$--$68\,\kms$, depending on the treatment), within 0.5--$1.4\sigma$ of the blue-arm value; however, the phase offset of the red-arm fit to the line windows, $\phi_0=-0.052\pm0.026$, differs from zero by $2\sigma$. Neither telluric absorption nor residual twilight accounts for the lower semi-amplitude, the offset is not a timing error, and the CarPy reduction reproduces the phase offset. We have not identified its cause, and we do not use the red arm for the orbital solution. The systemic velocity depends on the template at the level of $\pm5\,\kms$. The other variants that we tested shift $K_1$ by approximately $5\,\kms$ or less, within the jackknife uncertainty, which we have not enlarged to account for them.

\section{Light curve modeling} \label{subsec:lightcurve}

\begin{figure*}[tp!]
\centering
\includegraphics[width=\textwidth]{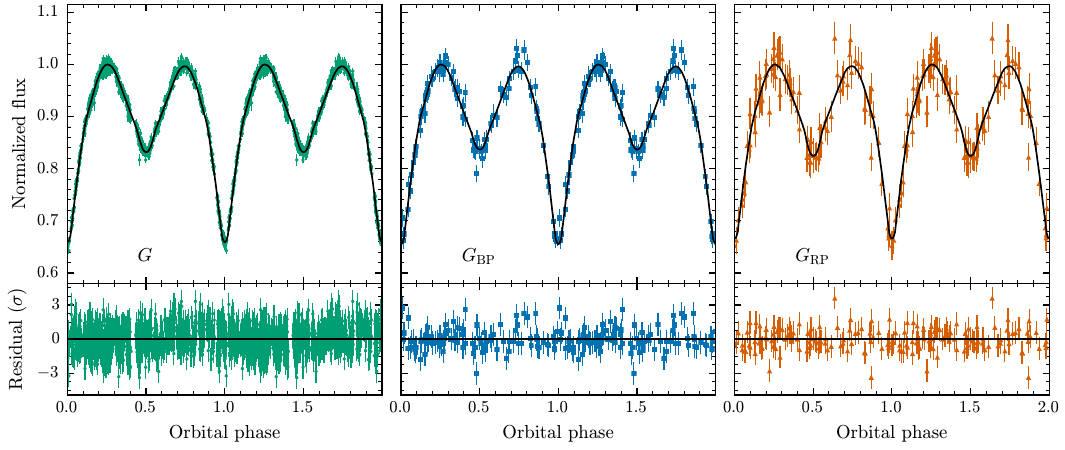}
\caption{Gaia DR4 photometry of \target\ in the $G$ band (843 per-CCD samples in 100 transits; green circles) and in the $G_{\rm BP}$ and $G_{\rm RP}$ bands (94 and 89 transits; blue squares and vermilion triangles), folded on the orbital ephemeris, with the maximum-posterior model of the adopted joint fit of the light curve, the spectrum, and $K_1$ ($q=0.653$, $i=78\fdg6$; $\chi^2=863$, 87, and 85 in the three bands, for 1026 measurements in total), consisting of a Roche-lobe-filling donor, a white dwarf, and an accretion disk with an irradiated edge. Fluxes are normalized to the maximum of the model in each band. The error bars are the uncertainties used in the fit. The lower panels show the residuals in units of these uncertainties. In $G$ the common-mode term of each transit, which enters the likelihood, is not shown. Phase zero corresponds to the eclipse of the donor by the disk. The data are repeated twice for clarity.
\label{fig:lc}}
\end{figure*}

We model the Gaia DR4 epoch photometry in the $G$, $G_{\rm BP}$, and $G_{\rm RP}$ bands using a custom GPU port of the \texttt{LCURVE} code \citep{2010MNRAS.402.1824C}, to which we added the occultation of the stars by the opaque disk. We verified the code without an occultation against the unmodified package, and the occultation against a direct ray-tracing test. The model consists of a Roche-lobe-filling donor, a white dwarf, and an opaque accretion disk around the white dwarf, and the three bands share a common geometry (Figure~\ref{fig:lc}). In $G$ we use the per-CCD samples of Figure~\ref{fig:family}, each modeled with its own 4.42\,s exposure, and account for the noise shared by the samples of one transit with a common-mode term of 0.35\% of the flux (Appendix~\ref{app:ccd}). The adopted model has $\chi^2=863$ for the 843 samples, so that the per-CCD uncertainties need no rescaling. In $G_{\rm BP}$ and $G_{\rm RP}$, which have no per-CCD samples, we use the transit-level photometry (94 and 89 transits), with the uncertainties inflated by factors of 2.18 and 3.25, chosen such that a smooth empirical curve fitted to each folded light curve has a reduced $\chi^2$ of unity. The radius of the white dwarf is tied to its mass through the \citet{1972ApJ...175..417N} mass--radius relation.

\begin{figure*}[tp!]
\centering
\includegraphics[width=\textwidth]{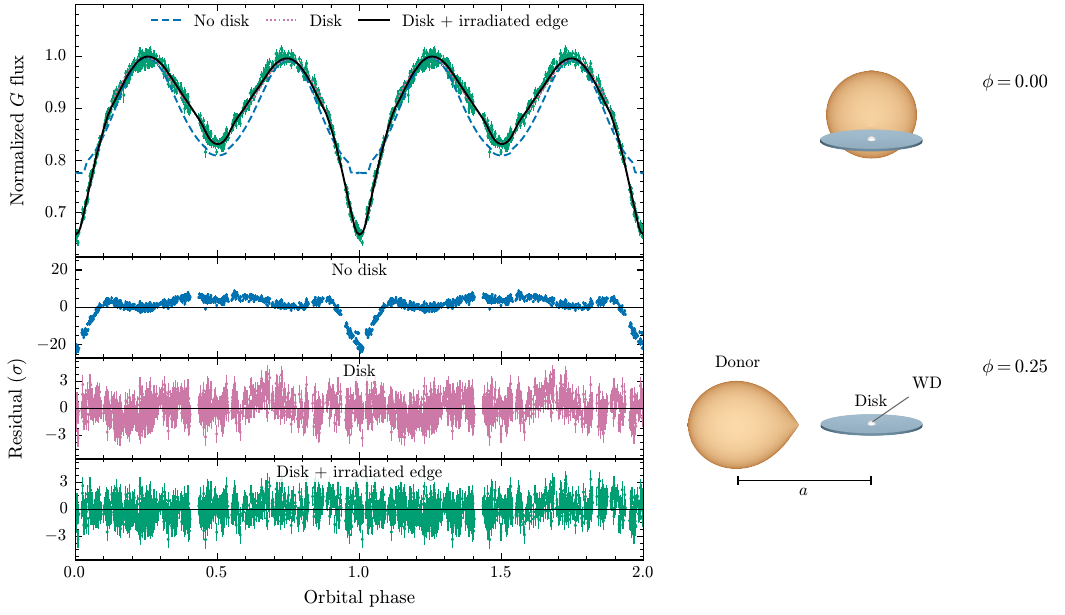}
\caption{Left: Gaia per-CCD $G$ photometry of \target\ (843 samples in 100 transits) with the best fits of three models to the $G$, $G_{\rm BP}$, and $G_{\rm RP}$ light curves together: no disk (dashed), an opaque disk (dotted), and a disk whose outer edge is irradiated by the donor (solid). The three lower panels show the $G$ residuals of each fit in units of the per-CCD uncertainties. The fits yield $\chi^2=13{,}582$, 1136, and 1034 for the 1026 measurements in the three bands. Right: the system, to scale, as seen by the observer at orbital phases 0 and 0.25, for the medians of the adopted posterior ($q=0.68$, $i=79\fdg1$, and a disk radius of $0.38\,a$). The bar indicates the orbital separation, $a=0.38\,\rsun$. The data are repeated twice for clarity.
\label{fig:nodisc}}
\end{figure*}

Similarly to ZTF~J2130+4420 \citep{2020ApJ...891...45K}, we obtain a poor fit to the light curve unless we include an accretion disk, which is required to reproduce the depth and shape of the deeper minimum. With our adopted limb- and gravity-darkening coefficients, a model with two stars alone yields $\chi^2=13{,}582$ for the 1026 measurements in the three bands, with the mass ratio, $q=M_{\rm sdO}/M_{\rm WD}$, driven to the lower bound of its allowed range, compared with $\chi^2=1136$ once a disk is included (Figure~\ref{fig:nodisc}). Including irradiation of the edge of the disk, which was added to \texttt{LCURVE} in order to model ZTF~J2130+4420, lowers $\chi^2$ by a further 102, to 1034. Without this irradiation, the best fit has $q=0.90$, and the light curve constrains the mass ratio only weakly. The donors in these systems are so luminous that the rim of the disk reprocesses a measurable amount of their light. In a fit to the transit-level photometry with the temperature of the white dwarf fixed at 20,000\,K, the disk and its irradiated edge together contribute 3.3\% of the $G$-band light outside the eclipse (orbital phases 0.11--0.89), and the white dwarf 0.15\%. We use their sum, 3.4\%, as the light that does not come from the donor in Sections~\ref{subsec:j1310} and \ref{subsec:params}. For our adopted solution (Section~\ref{subsec:params}), the outer radius of the disk, in units of the orbital separation $a$, is $R_{\rm disk}/a=0.381\pm0.007$, which is $0.92\pm0.02$ of the volume-equivalent Roche lobe radius of the white dwarf and $1.07\pm0.04$ times the tidal truncation radius of approximately $0.6a/(1+q)$ \citep{1977ApJ...216..822P,1995cvs..book.....W}, as expected for a disk truncated by tides at this mass ratio.

\subsection{Limb and gravity darkening}

The inferred mass ratio, and thus the component masses, are sensitive to the assumed limb- and gravity-darkening coefficients. This is not surprising, as the amplitude of the ellipsoidal modulation depends, to leading order, on the limb- and gravity-darkening coefficients as well as on the mass ratio, the radius of the donor relative to the orbital separation, and the inclination \citep{1993ApJ...419..344M}. For a Roche-lobe-filling donor, the relative radius is itself a function of $q$ alone \citep{1983ApJ...268..368E}, so that at a given inclination the observed amplitude maps directly onto $q$ through the darkening coefficients.

\citet{2020ApJ...891...45K} modeled ZTF~J2130+4420 using coefficients tabulated by \citet{2011A&A...529A..75C} for $\logg=5.0$, the highest surface gravity available at the time, and we initially adopted the same coefficients for \target. We then recomputed the coefficients for the Gaia bands from the specific intensities of additional TLUSTY models spanning the atmospheric parameters of the donor. Both the limb darkening and the gravity darkening are weaker than in the $\logg=5.0$ tables, the latter because the optical flux of a 50,000\,K atmosphere is less sensitive to temperature than that of a 42,000\,K atmosphere, with a gravity-darkening coefficient in $G$ of $\tau_G\approx0.20$--$0.23$ in place of 0.27. Of the two, it is the gravity darkening which matters most. In fits to the transit-level $G$ photometry with all else held fixed, exchanging the coefficients moves the best-fit mass ratio from $q=0.72$ to $q=0.62$, with no significant change in the quality of the fit (Table~\ref{tab:sens}), so that the light curve cannot distinguish between them. Thus, we adopt the TLUSTY limb darkening, and marginalize over the gravity-darkening coefficient with a flat prior of $\tau_G=0.19$--$0.27$.

We tested this procedure by fitting the Gaia DR4 light curve of ZTF~J2130+4420 with the same code. Using the coefficients of \citet{2020ApJ...891...45K}, we find $q=0.649$ and $i=86\fdg6$, consistent with their values of $q=0.617\pm0.015$ and $i=86\fdg4\pm1\fdg0$, which were derived from much higher signal-to-noise HiPERCAM photometry. The Gaia data alone allow $q=0.55$--$0.76$ at $\Delta\chi^2<4$, a range which contains the best fits with coefficients computed at the surface gravity of that star ($q=0.57$--$0.69$), and are thus not precise enough to test whether the parameters derived from the HiPERCAM photometry would change. Within that precision, the best-fit mass ratio of ZTF~J2130+4420 moves by less than its uncertainty, whereas that of \target\ moves by nearly twice its uncertainty, which we attribute to the higher temperature and the lower inclination of \target.

\subsection{Residual asymmetry and third light}

After fitting the light curve, a residual at the orbital frequency remains in the transit-level $G$ photometry, with the flux approximately 0.2\% below the model at phases 0.12--0.42 and 0.4\% above it at phases 0.58--0.88. This asymmetry has the opposite sign to the Doppler beaming of the donor, which dominates the flux of the system, and when we leave the beaming amplitude free, it is driven to zero ($\Delta\chi^2=-16.5$). A natural candidate for the origin of this signal is a bright spot where the accretion stream impacts the disk, producing an O'Connell effect similar to that seen in other systems of this kind. However, a spot at the ballistic stream--disk impact point which radiates radially outward does not improve the fit, and allowing the orientation of the emitting region to vary improves the fit by $\Delta\chi^2=-21$ only if the spot beams at an angle of $127^\circ$ from the outward radial direction, which is counterintuitive. The residual may thus suggest that the structure of the disk rim is more complex than our model. In any case, modeling this small effect has little impact on the parameters of the system (the mass ratio changes by 0.01), and we do not include a spot in our adopted model.

The two field stars $2\farcs0$ from \target\ could in principle dilute the Gaia photometry, particularly in $G_{\rm BP}$ and $G_{\rm RP}$, whose apertures are larger than that of $G$. However, fixing the third light to the value implied by their DECaPS2 fluxes degrades the fit by $\Delta\chi^2=+29$, and when the third light in those two bands is left free it is driven to zero. Leaving the third light free in all three bands improves the fit only marginally ($\Delta\chi^2=-3.3$ for three additional parameters, with 4.4\% in $G$), but lowers the mass ratio to $q=0.51$ and the masses to $M_{\rm WD}=0.56\,\msun$ and $M_{\rm sdO}=0.29\,\msun$. The implied donor radius of $0.110\,\rsun$ is disfavored by both the rotational and the photometric radius estimates of Section~\ref{subsec:params}. We therefore keep zero third light, no bright spot, and the fitted disk temperature as the reference assumptions of the adopted solution, and report the effect of each alternative in Table~\ref{tab:sens} rather than marginalizing over them. Conversely, forcing the disk to be hotter, and thus to contribute more eclipsed light, raises the mass ratio to $q=0.75$--$0.80$ at a cost of $\Delta\chi^2=+8$ to $+18$.

\section{Joint parameter estimates} \label{subsec:params}

We estimate the parameters of the system from a single likelihood that combines the light curve, the coadded spectrum, and the semi-amplitude. The light curve part is that of Section~\ref{subsec:lightcurve}, and the spectral part is the fit of the 21 windows of Section~\ref{subsec:atmosphere}. We impose our spectroscopic measurement, $K_1=449\pm11\,\kms$, as a Gaussian prior on the radial velocity semi-amplitude of the donor, which sets the mass scale. Table~\ref{tab:priors} lists the free parameters and their priors, and Appendix~\ref{app:priors} gives the remaining details of the fit. The surface gravity and the rotational broadening of the donor are not free parameters. For each set of $q$, $i$, and $K_1$, the orbital period fixes the separation, the masses, and the volume-equivalent radius of the Roche lobe, and thus $\logg$, which selects the model atmosphere. The line profile is computed with the Roche-surface synthesis of Section~\ref{subsec:atmosphere} for a synchronously rotating donor. No prior on $\logg$ or $\vsini$ is used, and the information that the spectrum and the light curve share through the Roche geometry is counted once.

\begin{figure*}[tp!]
\centering
\includegraphics[width=\textwidth]{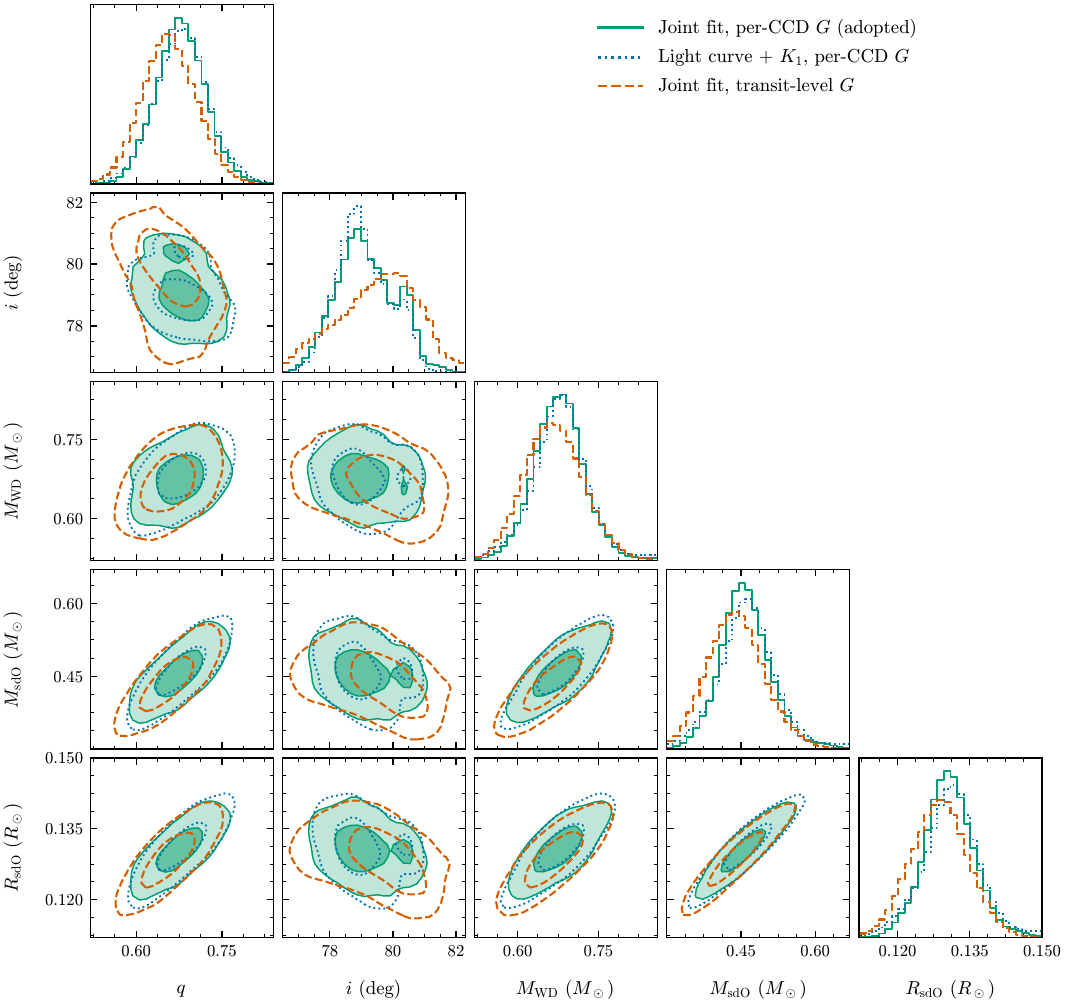}
\caption{Posterior distributions of the mass ratio, inclination, component masses, and donor radius of \target. The filled green contours and solid histograms show the adopted joint fit of the light curve (with the per-CCD $G$ photometry), the spectrum, and $K_1$; the dotted blue lines show the light curve and $K_1$ alone with the same photometry, and the dashed orange lines the joint fit with the transit-level $G$ photometry. The contours enclose 39.3\% and 86.5\% of the probability ($1\sigma$ and $2\sigma$ in two dimensions). The secondary maximum near $i=80\fdg3$ in the per-CCD fits corresponds to the branch with a hotter white dwarf and a cooler disk (Section~\ref{subsec:params}). All are conditional on the model: a Roche-lobe-filling donor, an opaque disk with an irradiated edge, a white dwarf mass--radius relation, and the treatment of limb and gravity darkening described in Section~\ref{subsec:lightcurve}.
\label{fig:corner}}
\end{figure*}

\begin{table}[tp!]
\caption{Parameters of \target. \label{tab:params}}
\centering
\scriptsize
\setlength{\tabcolsep}{2.5pt}
\begin{tabular}{lc}
\hline\hline
\multicolumn{1}{c}{Parameter} & \multicolumn{1}{c}{Value} \\
\hline
\multicolumn{2}{c}{\emph{Astrometry and photometry (Gaia DR4)}}\\
RA, Dec (ICRS) & 13:10:19.74 -53:19:29.4 \\
Galactic $l$, $b$ & $305\fdg79$, $+9\fdg44$ \\
Parallax, corrected (mas) & $0.729\pm0.041$ \\
Distance (kpc) & $1.38^{+0.08}_{-0.07}$ \\
$\mu_\alpha\cos\delta$, $\mu_\delta$ (mas\,yr$^{-1}$) & $-5.104\pm0.011$, $+1.035\pm0.015$ \\
$G$, out of eclipse (mag) & 16.09\tablenotemark{b} \\
$A_V$ (mag) & $1.38\pm0.10$ \\
\hline
\multicolumn{2}{c}{\emph{Ephemeris}}\\
$T_0$ (${\rm BMJD_{TDB}}$) & 59211.370995(16) \\
$P$ at $T_0$ (s) & 2186.116348(14) \\
$\dot{P}$ ($10^{-12}\,\mathrm{s\,s^{-1}}$) & $-3.07\pm0.35$ \\
\hline
\multicolumn{2}{c}{\emph{Spectroscopy (stand-alone)}}\\
$\vsini$, spherical profile ($\kms$) & $274\pm17$\tablenotemark{a} \\
$\vsini$, volume-equivalent ($\kms$) & $265\pm17$ \\
$K_1$ ($\kms$) & $449\pm11$ \\
$\gamma$ ($\kms$) & $-12\pm10$ \\
\hline
\multicolumn{2}{c}{\emph{Joint light curve + spectrum + $K_1$ (adopted)}}\\
$q=M_{\rm sdO}/M_{\rm WD}$ & $0.677^{+0.042}_{-0.040}$ \\
$i$ (deg) & $79.1^{+1.3}_{-0.8}$ \\
$M_{\rm WD}$ ($\msun$) & $0.677^{+0.041}_{-0.044}$ \\
$M_{\rm sdO}$ ($\msun$) & $0.456^{+0.050}_{-0.043}$ \\
$R_{\rm sdO}$ ($\rsun$, volume-equivalent) & $0.131\pm0.005$ \\
$\logg$ (cgs) & $5.866\pm0.013$ \\
$\vsini$, volume-equivalent ($\kms$) & $257\pm9$ \\
$\teff$ (K) & $50{,}100^{+1300}_{-1200}$\tablenotemark{c} \\
$\log(n_{\rm He}/n_{\rm H})$ & $-0.63^{+0.12}_{-0.13}$\tablenotemark{d} \\
$K_1$ ($\kms$) & $443\pm11$ \\
$a$ ($\rsun$) & $0.378\pm0.009$ \\
$R_{\rm disk}/a$ & $0.381\pm0.007$ \\
$R_{\rm disk}/R_{L,{\rm WD}}$ & $0.92\pm0.02$ \\
$\mathcal{M}$ ($\msun$, dynamical) & $0.482^{+0.039}_{-0.037}$ \\
\hline
\multicolumn{2}{c}{\emph{Other radius estimates}}\\
$R_{\rm vol}$, from $\vsini$ ($\rsun$) & $0.135\pm0.008$ \\
$R_{\rm sdO}$, from $G$, parallax, $A_V$ ($\rsun$) & $0.139^{+0.011}_{-0.010}$ \\
\hline
\end{tabular}
\begin{tablenotes}
\scriptsize
\tblnotetext{a}{With a prior of $\logg=5.87\pm0.03$ from the Roche geometry (Section~\ref{subsec:atmosphere}).}
\tblnotetext{b}{Mean of the DR4 epoch photometry outside the eclipse (orbital phases 0.11--0.89), on the DR4 photometric system \citep{DR4-DPACP-281}.}
\tblnotetext{c}{Posterior uncertainty inflated by 10\% (Section~\ref{subsec:params}); from a single-atmosphere fit, which underestimates $\teff$ by approximately 0.5--0.7\,kK (Section~\ref{subsec:atmosphere}); not corrected.}
\tblnotetext{d}{From a single-atmosphere fit, which underestimates the abundance by approximately 0.04\,dex (Section~\ref{subsec:atmosphere}); not corrected.}
\end{tablenotes}
\end{table}

Sampling the posterior with \texttt{emcee} (Appendix~\ref{app:priors}), we find
\begin{align}
M_{\rm WD}&=0.677^{+0.041}_{-0.044}\ \msun, & M_{\rm sdO}&=0.456^{+0.050}_{-0.043}\ \msun,\nonumber\\
q&=0.677^{+0.042}_{-0.040}, & i&=79\fdg1^{+1.3}_{-0.8},\\
R_{\rm sdO}&=0.131\pm0.005\ \rsun, & \teff&=50{,}100^{+1300}_{-1200}\ \mathrm{K},\nonumber
\end{align}
with $\logg=5.866\pm0.013$, a volume-equivalent $\vsini=257\pm9\,\kms$, and $\log(n_{\rm He}/n_{\rm H})=-0.63^{+0.12}_{-0.13}$ (Table~\ref{tab:params} and Figure~\ref{fig:corner}), in agreement with the stand-alone atmospheric fit of Section~\ref{subsec:atmosphere} to within $0.1\sigma$ in $\teff$ and in the helium abundance. We have inflated the posterior uncertainty of $\teff$ by 10\%, because in fits to 100 synthetic spectra with independent noise the posterior medians scatter about the true values by 1.10 times the posterior width in $\teff$. This inflation accounts for noise at a fixed geometry, not for systematic errors of the models or of the normalization (Section~\ref{subsec:atmosphere}). The semi-amplitude is drawn slightly below its prior, to $443\pm11\,\kms$. The data sets are consistent with each other, as the maximum-posterior model has $\chi^2=1035.0$ for the light curve and $\chi^2=1992.7$ for the spectrum, compared with 1032.3 and 1988.7 for fits of each data set alone, in which $\logg$ and $\vsini$ are not tied to the geometry. Among the choices that we tested, the relative weight of the spectrum, the scaling of the photometric and spectral uncertainties, and the value of the common-mode term each change $q$ by at most 0.004 (Table~\ref{tab:sens}).

The light curve and $K_1$ alone, without the spectrum, yield $q=0.680^{+0.043}_{-0.044}$, $M_{\rm WD}=0.680^{+0.045}_{-0.047}\,\msun$, and $M_{\rm sdO}=0.463\pm0.053\,\msun$, within $0.1\sigma$ of the joint fit. The masses are determined mainly by the light curve and $K_1$, and the spectrum, through the surface gravity and the rotational broadening, narrows the posterior only slightly and is consistent with synchronous rotation at the radius implied by the light curve. With the transit-level $G$ photometry in place of the per-CCD samples, the joint fit gives $q=0.657^{+0.047}_{-0.045}$ and $M_{\rm WD}=0.666^{+0.054}_{-0.051}\,\msun$, within $0.5\sigma$ of the adopted values. We tested the procedure on synthetic data computed from the maximum-posterior parameters, at the times and with the uncertainties of the observations, including the common-mode term of each Gaia transit. Without added noise, $q$, $i$, the masses, the radius, $\logg$, $K_1$, $\teff$, and the helium abundance were recovered to within $0.3\sigma$. In five realizations with noise, the mean offsets of $q$, the masses, the radius, and $\logg$ were $+0.3\sigma$ to $+0.7\sigma$, within about $1\sigma$ of the noise-free offsets given the standard error of $0.45\sigma$ on a mean of five. However, $\teff$ and the helium abundance were recovered high in all five realizations, by $1.0\sigma$ and $1.1\sigma$ on average. Fits to 100 synthetic spectra with independent noise at the true geometry show no such bias, although means as high as those of the five realizations occurred in only 0.4\% of sets of five drawn from these fits, and the offsets of the geometry do not account for them either. We attribute the high values in the five realizations to noise, although we cannot exclude an effect that arises only in the joint fit (Table~\ref{tab:sens}).

We consider two further checks on the radius of the donor. The first is the rotational broadening of Section~\ref{sec:spectroscopy}, which yields $R_{\rm vol}=0.135\pm0.008\,\rsun$ for synchronous rotation and the inclination of the light curve solution, after the calibration for the Roche geometry. The second is the angular diameter. We compare the mean out-of-eclipse DR4 flux in $G$ \citep[$G=16.09$;][]{DR4-DPACP-281} with the surface flux of the adopted TLUSTY model integrated through the DR4 passband, and use the distance and extinction of Section~\ref{sec:discovery}. We find $R_{\rm sdO}=0.139^{+0.011}_{-0.010}\,\rsun$, where the uncertainty is dominated by the distance (5.7\%) and the extinction (4\% per 0.1\,mag in $A_V$). We use only the $G$ band for this estimate, as it is the band least affected by the neighboring stars, and we remove the 3.4\% of the $G$-band light that the light curve model assigns to the disk and the white dwarf. The lower extinction of the \citet{2025ApJ...992...39Z} map would imply approximately $0.12\,\rsun$. The DECaPS2 fluxes, which are calibrated independently of Gaia, are brighter than the Gaia DR4 scale in this field, as for 115 isolated field stars, the $G$ magnitude synthesized from the DECaPS2 fluxes is brighter than the DR4 value by a median of 0.055\,mag. Once DECaPS2 is placed on the DR4 scale with this offset (Figure~\ref{fig:sed}), normalizing the model to DECaPS2 instead of $G$ would raise the radius by only 0.5\%. The rotational and photometric estimates are $0.4\sigma$ and $0.7\sigma$ larger, respectively, than the radius inferred from the light curve and $K_1$ alone ($0.131\pm0.005\,\rsun$), and agree with one another. They are complementary rather than strictly independent, as the first shares the inclination and the Roche-constrained surface gravity with the rest of the analysis, and the second shares the model atmosphere and the estimate of the non-donor light from the light curve model.

The temperature of the white dwarf is unconstrained by the Gaia data, as the white dwarf contributes at most of order 1\% of the optical light even at a temperature of 100,000\,K, and its posterior spans the full prior range of 10,000--160,000\,K. In fits of the light curve alone, a hot white dwarf with a cool disk and a cool white dwarf with a hot disk fit the transit-level photometry almost equally well, with mass ratios that differ by approximately 0.06. The per-CCD photometry favors the second of these, consistent with the higher mass ratio of the per-CCD joint fit. Both branches lie within the adopted posterior, in which they form two modes of the inclination, near $79\fdg0$ and $80\fdg3$, and the quoted 68\% interval of $i$ ($78\fdg3$--$80\fdg3$) spans both.

The measured orbital decay provides a further consistency check. For the dynamical chirp mass of our adopted solution, $\mathcal{M}=0.48\pm0.04\,\msun$, the gravitational radiation of two point masses in a circular orbit \citep{1964PhRv..136.1224P} gives $\dot{P}_{\rm GR}=(-3.0\pm0.4)\times10^{-12}\,\mathrm{s\,s^{-1}}$, in agreement with the measured $(-3.07\pm0.35)\times10^{-12}\,\mathrm{s\,s^{-1}}$. Conversely, attributing the decay entirely to gravitational radiation yields a timing-equivalent chirp mass of $\mathcal{M}=0.49\pm0.03\,\msun$. This agreement constrains only the net period derivative, as tides and mass transfer also contribute, we have not modeled them, and contributions of opposite sign could in principle cancel. As a rough guide, conservative mass transfer from the less massive donor widens the orbit and reduces $|\dot{P}|$ by approximately 5\% for every $10^{-9}\,\msun\,\mathrm{yr^{-1}}$, which is below our precision at the rates expected for the transfer of a residual hydrogen envelope. Taken at face value, the difference between the measured and predicted values, $(-0.1\pm0.5)\times10^{-12}\,\mathrm{s\,s^{-1}}$, shows no positive excess that would indicate mass transfer, and corresponds to $|\dot{M}|\lesssim6\times10^{-9}\,\msun\,\mathrm{yr^{-1}}$ at $2\sigma$ under that assumption. The orbital evolution is thus consistent with being driven by gravitational radiation.

\section{Galactic orbit} \label{subsec:orbit}

The precise Gaia astrometry, combined with the systemic velocity measured from our spectroscopy, allows us to constrain the orbit of \target\ around the Galaxy. We corrected the systemic velocity for the gravitational redshift of the donor ($2.2\,\kms$), and integrated the orbit in the Milky Way potential of \citet{2017MNRAS.465...76M} using \texttt{galpy} \citep{2015ApJS..216...29B}, adopting the solar motion of \citet{2010MNRAS.403.1829S} and a height of the Sun above the plane of 20.8\,pc \citep{2019MNRAS.482.1417B}, and propagating the uncertainties in the distance, proper motion, and systemic velocity with a Monte Carlo simulation.

\begin{figure*}[tp!]
\centering
\includegraphics[width=\textwidth]{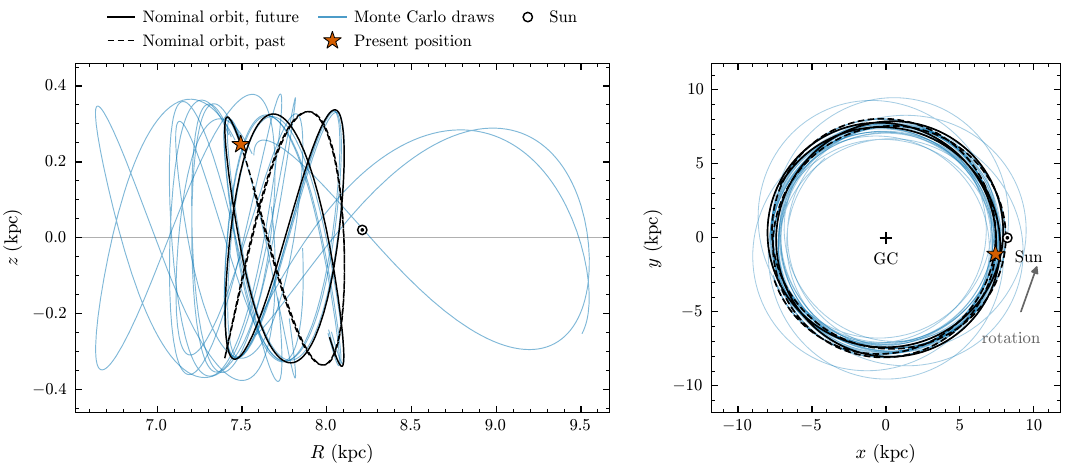}
\caption{Galactic orbit of \target\ in the potential of \citet{2017MNRAS.465...76M}. Left: the meridional plane, with the nominal orbit over the next (solid) and the past (dashed) 0.25\,Gyr, and eight Monte Carlo draws over the next 0.25\,Gyr. Right: the Galactic plane, with the nominal orbit over the next and the past 0.5\,Gyr and the same eight draws over 0.5\,Gyr in each direction. The Galactic center (GC), the Sun, the present position of \target, and the sense of Galactic rotation are marked.
\label{fig:orbit}}
\end{figure*}

\target\ currently lies 7.49\,kpc from the Galactic center and 0.25\,kpc above the plane, with velocities relative to the local standard of rest of $(U,V,W)=(-25.1^{+6.2}_{-6.0},\,+5.9^{+8.1}_{-8.2},\,+14.0\pm1.7)\,\kms$. Its orbit is nearly circular, with an eccentricity of $e=0.05^{+0.02}_{-0.01}$, pericenter and apocenter distances of 7.4 and 8.1\,kpc, and a maximum height above the plane of just $0.34\pm0.02$\,kpc (Figure~\ref{fig:orbit}). This result does not depend on the uncertainty in $\gamma$ or on the choice of potential (Table~\ref{tab:sens}). These are the kinematics of the thin disk. With the velocity ellipsoids and local population fractions of \citet[][their Appendix~A]{2014A&A...562A..71B}, the ratio of the thick-disk to the thin-disk probability is $TD/D=0.015$, well below their threshold of 0.5 for thin-disk stars. \target\ thus orbits with the thin disk population, as do ZTF~J2130+4420, ZTF~J2055+4651, PTF1~J2238+7430, and CD$-$30$^\circ$11223 \citep{2020ApJ...891...45K,2020ApJ...898L..25K,2022ApJ...925L..12K,2013A&A...554A..54G}. The thin disk orbit is consistent with a young system. If, like ZTF~J2130+4420, the donor descends from a star of $\gtrsim2\,\msun$, the main-sequence lifetime of the progenitor was $\lesssim1$\,Gyr \citep{2020ApJ...891...45K,2020ApJ...898L..25K}; however, the kinematics alone do not exclude an older thin-disk star.

\section{Discussion and conclusions} \label{sec:conclusions}

White dwarfs accreting from hot subdwarfs are one of the most compelling potential channels for producing Type Ia supernovae, and represent an important population of millihertz gravitational wave sources.

The systematic search of Gaia time series that discovered \target\ also recovered 18 known ultracompact binaries (Table~\ref{tab:known}), among them ZTF~J1946+3203, ZTF~J2130+4420, ZTF~J2055+4651, and the two ATLAS discoveries ATLAS~J1138$-$5139 and ATLAS~J1013$-$4516. \target\ is absent from the hot subdwarf catalogs of \citet{2019A&A...621A..38G}, \citet{2020A&A...635A.193G}, and \citet{2022A&A...662A..40C}, and from the white dwarf catalogs of \citet{2019MNRAS.482.4570G,2021MNRAS.508.3877G}. To understand why, we applied the published selection criteria of each catalog to the Gaia DR2 \citep{2018A&A...616A...1G} or EDR3 \citep{2021A&A...649A...1G} values on which it was based. The color of \target\ does not exclude it, as its observed color, although much redder than those of single hot subdwarfs, is well inside the color windows of both hot subdwarf selections (Figure~\ref{fig:cmd}). \citet{2019A&A...621A..38G} required a parallax error below 10\% for sources in crowded fields, and the DR2 parallax error of \target\ is 14\%, so it was removed at this step. The catalog of \citet{2020A&A...635A.193G} is a compilation of spectroscopically identified hot subdwarfs, and no spectrum of \target\ had been published. With its EDR3 values, \target\ satisfies every published criterion of the parallax selection of \citet{2022A&A...662A..40C}, and we have not been able to identify why it is absent from that catalog. The white dwarf catalogs exclude it as too luminous, as the source is 2\,mag brighter than their limits at its color. The published searches of ATLAS and \emph{TESS} light curves for ultracompact binaries targeted the $\approx1.3$ million white dwarf candidates of \citet{2021MNRAS.508.3877G} \citep{2025ApJ...987..206C,2026ApJ..1000..237C}, and \emph{TESS} searches for variable hot subdwarfs drew their targets from Gaia-based catalogs of hot subdwarf candidates \citep{2022ApJ...928...20B,2024A&A...684A.118U,2025A&A...700A..71K}. Because \target\ is absent from these catalogs, it could not have entered any of these searches, even though its signal is readily detected in the ATLAS and \emph{TESS} data. At a declination of $-53^\circ$, it also lies outside the ZTF footprint. Had it been north of a declination of $-30^\circ$, the systematic search of all 1.3 billion sources in ZTF would almost certainly have recovered it. Its discovery illustrates what Gaia adds to these searches: a single search of every source with sufficient epoch photometry across both hemispheres, with the angular resolution to reach into crowded fields such as that of \target, at $b=+9\fdg4$ and with two field stars $2\farcs0$ away. That being said, the fact that the other sources with similar light curves recovered from the search of 1.64 billion Gaia sources were largely already known ultracompact binaries (only two of the 10 sources that we classify as eclipsing/ellipsoidal by eye, other than \target, are not on our list of known systems) suggests that synoptic surveys have revealed most eclipsing accreting white dwarf--hot subdwarf binaries brighter than $G\approx18$, whose strongly unequal minima, from a disk eclipse of the donor, give them away as Roche-lobe-filling binaries. The Gaia search is itself sensitive to this class, as it recovers 10 of the 11 ZTF and ATLAS discoveries that we classify as ellipsoidal variables with unequal minima, and the exception is an unconfirmed photometric candidate that shows no signal in the Gaia data (Section~\ref{subsec:known}), whereas the other known systems it misses are faint, eclipse-dominated, or accreting. This conclusion rests on our visual classification of the 89 sources, which leaves 73 mostly red sources whose signals may not be real and six sources near the white dwarf sequence that are probably rotating magnetic white dwarfs, and on the recovery of known systems rather than a quantified selection function. The search did uncover two other new candidates with ellipsoidal light curves and differential minima, one of them a known hot subdwarf candidate, which will be followed up spectroscopically (Section~\ref{subsec:j1310}). However, only \target\ stood out as an obvious analog of the known sub-hour eclipsing white dwarf--hot subdwarf binaries in which the white dwarf is accreting. The search nonetheless still misses fainter known systems with clear photometric variability. For example, the 7.9 minute AM~CVn system ZTF~J0546+3843 \citep{2024ApJ...977..262C}, which has pronounced unequal minima and $G=19.4$, has DR4 epoch photometry but falls below our detection threshold ($S=16$ at its period, compared with $S\geq30$). This search is therefore a pilot: the unequal-minima sample of sources with search periods below 30 minutes was the low-hanging fruit of the catalog of 1.64 billion periodograms, and extracting the fainter and less conspicuous systems from it will require further refinement of the selection, which we will pursue in future work.

\target\ emits gravitational radiation at a frequency of 0.91\,mHz, with a strain amplitude of $\mathcal{A}=(1.2\pm0.2)\times10^{-22}$. Using \texttt{LEGWORK} \citep{2022ApJS..260...52W} with the sky-averaged sensitivity curve of \citet{2019CQGra..36j5011R} and its Galactic confusion foreground, and accounting for the nearly edge-on inclination, we estimate a \emph{LISA} signal-to-noise ratio of $4.2^{+0.9}_{-0.8}$ after 4 years of observation and 6.6 or 7.6 after 10 years, depending on whether the confusion foreground is held at its four-year level or declines as more binaries are resolved \citep{2021PhRvD.104d3019K}. The system is thus near the threshold of detectability, as searches for resolvable Galactic binaries typically adopt a detection threshold of ${\rm S/N}=7$ \citep{2024arXiv240207571C}, and \target\ would therefore likely be detected only in an extended mission. Given that \target\ is among the nearest known systems of its kind, we expect that only a fairly short list of binaries hosting hot subdwarfs are likely to be detectable gravitational wave sources. The reason is twofold. Hot subdwarfs are luminous, so we readily detect them at distances beyond a kiloparsec; however, their space density is much lower than that of white dwarfs, and thus the number of examples at small distances is very limited. Hot subdwarfs also have lower densities than white dwarfs, and thus fill their Roche lobes at longer orbital periods, reducing their gravitational wave frequency and strain. We thus expect only a handful of binaries hosting hot subdwarfs to feature in the \emph{LISA} source catalog, dominated by very bright, nearby examples such as \target, though a quantitative yield requires a population calculation which we have not attempted.

The mass of the white dwarf in \target, $M_{\rm WD}=0.68\pm0.04\,\msun$, is likely too low for the system to produce a normal Type Ia supernova. Models of bare sub-Chandrasekhar detonations suggest that white dwarfs below $\simeq0.85\,\msun$ do not produce events resembling observed Type Ia supernovae \citep{2018ApJ...854...52S}, and in double-detonation models only a total mass above $0.9\,\msun$ yields enough $^{56}$Ni to power a light curve like that of a normal Type Ia supernova \citep{2019ApJ...873...84P}. A thicker helium shell does not compensate for a low-mass core, at least for the shells that have been modeled. In the same models, white dwarfs below $0.8\,\msun$ with the thickest shells considered ($0.08\,\msun$, thinner than the shell that \target\ would need to accrete) produce spectra that are completely line-blanketed below 5200\,\AA, unlike any observed Type Ia supernova \citep{2019ApJ...873...84P}, and double detonations with a total mass below $\sim0.9\,\msun$ have nebular spectra resembling those of calcium-rich transients \citep{2021ApJ...906...65P}. The two known detached progenitor candidates host white dwarfs of $\approx0.75\,\msun$ which are predicted to reach $\approx0.9\,\msun$, with a helium shell of 0.15--$0.17\,\msun$, before detonating as peculiar thermonuclear supernovae \citep{2013A&A...554A..54G,2022ApJ...925L..12K}. \target\ would need to accrete $0.22\pm0.04\,\msun$ to reach $0.9\,\msun$, more than the helium shells predicted for those systems unless its white dwarf lies in the upper tail of our mass posterior ($M_{\rm WD}>0.75\,\msun$ has a probability of 6\%); otherwise, a detonation would more plausibly produce a calcium-rich or other peculiar transient. Nonetheless, the system is an illustrative example that white dwarfs accreting from helium-star companions exist throughout the Galaxy, and at least some of them are likely to be Type Ia progenitors. Curiously, many of these systems, including \target, belong to the thin disk, consistent with an origin in relatively young stellar populations. This may imply that supernovae arising from this channel have some degree of preference for galaxies with recent or ongoing star formation.

\section*{Acknowledgments}
We thank S.~G.~Ridolfo, PI of the Magellan program under which these data were obtained, for carrying out the MIKE observations. This paper includes data gathered with the 6.5 meter Magellan Telescopes located at Las Campanas Observatory, Chile.

This work has made use of data from the European Space Agency (ESA) mission \emph{Gaia} (\url{https://www.cosmos.esa.int/gaia}), processed by the \emph{Gaia} Data Processing and Analysis Consortium (DPAC, \url{https://www.cosmos.esa.int/web/gaia/dpac/consortium}). Funding for the DPAC has been provided by national institutions, in particular the institutions participating in the \emph{Gaia} Multilateral Agreement.

This paper includes data collected by the \emph{TESS} mission, which are publicly available from the Mikulski Archive for Space Telescopes (MAST). Funding for the \emph{TESS} mission is provided by NASA's Science Mission Directorate.

This work has made use of data from the Asteroid Terrestrial-impact Last Alert System (ATLAS) project. The Asteroid Terrestrial-impact Last Alert System (ATLAS) project is primarily funded to search for near earth asteroids through NASA grants NN12AR55G, 80NSSC18K0284, and 80NSSC18K1575; byproducts of the NEO search include images and catalogs from the survey area. This work was partially funded by Kepler/K2 grant J1944/80NSSC19K0112 and HST GO-15889, and STFC grants ST/T000198/1 and ST/S006109/1. The ATLAS science products have been made possible through the contributions of the University of Hawaii Institute for Astronomy, the Queen's University Belfast, the Space Telescope Science Institute, the South African Astronomical Observatory, and The Millennium Institute of Astrophysics (MAS), Chile. We used the ATLAS forced photometry server \citep{2021TNSAN...7....1S}.

We used light curves from the All-Sky Automated Survey for Supernovae (ASAS-SN) Sky Patrol \citep{2014ApJ...788...48S,2017PASP..129j4502K}.

This research uses services or data provided by the Astro Data Lab \citep{2014SPIE.9149E..1TF,2020A&C....3300411N}, which is part of the Community Science and Data Center (CSDC) Program of NSF NOIRLab. NOIRLab is operated by the Association of Universities for Research in Astronomy (AURA), Inc.\ under a cooperative agreement with the U.S.\ National Science Foundation. This project used data obtained with the Dark Energy Camera (DECam), which was constructed by the Dark Energy Survey (DES) collaboration. Funding for the DES Projects has been provided by the US Department of Energy, the US National Science Foundation, the Ministry of Science and Education of Spain, the Science and Technology Facilities Council of the United Kingdom, the Higher Education Funding Council for England, the National Center for Supercomputing Applications at the University of Illinois at Urbana-Champaign, the Kavli Institute for Cosmological Physics at the University of Chicago, Center for Cosmology and Astro-Particle Physics at the Ohio State University, the Mitchell Institute for Fundamental Physics and Astronomy at Texas A\&M University, Financiadora de Estudos e Projetos, Funda\c{c}\~ao Carlos Chagas Filho de Amparo \`a Pesquisa do Estado do Rio de Janeiro, Conselho Nacional de Desenvolvimento Cient\'ifico e Tecnol\'ogico and the Minist\'erio da Ci\^encia, Tecnologia e Inova\c{c}\~ao, the Deutsche Forschungsgemeinschaft and the Collaborating Institutions in the Dark Energy Survey. The Collaborating Institutions are Argonne National Laboratory, the University of California at Santa Cruz, the University of Cambridge, Centro de Investigaciones En\'ergeticas, Medioambientales y Tecnol\'ogicas--Madrid, the University of Chicago, University College London, the DES-Brazil Consortium, the University of Edinburgh, the Eidgen\"ossische Technische Hochschule (ETH) Z\"urich, Fermi National Accelerator Laboratory, the University of Illinois at Urbana-Champaign, the Institut de Ci\`encies de l'Espai (IEEC/CSIC), the Institut de F\'isica d'Altes Energies, Lawrence Berkeley National Laboratory, the Ludwig-Maximilians Universit\"at M\"unchen and the associated Excellence Cluster Universe, the University of Michigan, NSF NOIRLab, the University of Nottingham, the Ohio State University, the OzDES Membership Consortium, the University of Pennsylvania, the University of Portsmouth, SLAC National Accelerator Laboratory, Stanford University, the University of Sussex, and Texas A\&M University. This work is based in part on observations at NSF Cerro Tololo Inter-American Observatory, a program of NSF NOIRLab, which is managed by the Association of Universities for Research in Astronomy (AURA) under a cooperative agreement with the U.S.\ National Science Foundation.

This research has made use of the SVO Filter Profile Service ``Carlos Rodrigo'', funded by MCIN/AEI/10.13039/501100011033/ through grant PID2023-146210NB-I00 \citep{2012ivoa.rept.1015R,2020sea..confE.182R,2024A&A...689A..93R}. We used the JPL Horizons on-line solar system data and ephemeris computation service \citep{1996DPS....28.2504G} for the position of the \emph{TESS} spacecraft. This research made use of NASA's Astrophysics Data System Bibliographic Services.

The authors thank the invaluable labor of the maintenance and clerical staff at their respective institutions, whose contributions make scientific discoveries a reality.

\section*{Author contributions}
K.B.B. designed and directed this work and, making extensive use of Claude Code (Anthropic), developed the custom software and performed the analysis presented here. K.B.B. wrote the first draft of the manuscript; the agent then assisted by filling in details from the analysis, supplying the figures, and polishing the text, with K.B.B. reviewing every revision. The work was carried out in two agentic sessions under his direction: one ran the systematic search of the Gaia DR4 epoch photometry that discovered \target\ (Section~\ref{sec:discovery}), and the other carried out the analysis that followed, from the reduction of the MIKE spectra, the atmospheric and radial-velocity analysis, the eclipse timing and the light-curve and joint modeling to the figures, and the revision of the text. The analysis of \target\ closely follows analyses of similar systems that K.B.B. carried out before such tools were available \citep[e.g.,][]{2020ApJ...905...32B}; he therefore guided the agent through a very similar recipe, making the analysis decisions and reviewing its output and figures, and checked the robustness of the approach by having the agent re-analyze the similar system ZTF~J2130+4420 with the same methods (Section~\ref{subsec:lightcurve}). The agent wrote and ran the analysis code and recomputed the quantities quoted in the text directly from the data products, and it checked the claims of the manuscript against the data and the literature citations against the cited papers. The agent ran on Anthropic's Claude Fable 5.2 and Claude Opus 5.5, which together did most of the analysis. OpenAI's GPT-6 Astra, the only non-Anthropic model used, run through Codex as an independent referee, read the manuscript against its tables and figures in two rounds and returned ranked findings on internal consistency, scope of claims, and figure presentation, which the agent verified against the data products and implemented under K.B.B.'s review. The search ran from 2026 December 5, the MIKE spectra were obtained on 2026 December 7 (UT), and the manuscript was revised from K.B.B.'s draft between 2026 December 8 and 9. The analysis and figure scripts for \target, together with the data products they read, are kept in a public GitHub repository (see Data availability). K.B.B. is responsible for all results presented here. A.H. helped carry out the MIKE observations of \target\ and contributed feedback and comments on the manuscript.

\section*{Data availability}
The reduced MIKE spectra, the derived data products, and the analysis and figure scripts for \target\ are available in a public GitHub repository, \url{https://github.com/kburdge/GaiaJ1310-5319}. All other data used in this work are publicly available from the archives and data releases cited in the text.

\facilities{Gaia, Magellan:Clay (MIKE), TESS, ATLAS, ASAS-SN, Blanco (DECam), Astro Data Lab}

\software{numpy \citep{2020Natur.585..357H},
          scipy \citep{2020NaMet..17..261V},
          matplotlib \citep{2007CSE.....9...90H},
          astropy \citep{2013A&A...558A..33A,2018AJ....156..123A,2022ApJ...935..167A},
          astroquery \citep{2019AJ....157...98G},
          Astrocut \citep{2019ascl.soft05007B},
          emcee \citep{2013PASP..125..306F},
          galpy \citep{2015ApJS..216...29B},
          dustmaps \citep{2018JOSS....3..695G},
          dust\_extinction \citep{2024JOSS....9.7023G},
          LCURVE \citep{2010MNRAS.402.1824C},
          TLUSTY and SYNSPEC \citep{1995ApJ...439..875H,2021arXiv210402829H},
          OpenWD \citep{2026arXiv261200134E},
          CarPy \citep{2000ApJ...531..159K,2003PASP..115..688K}
          }

\begin{appendix}

\section{Sensitivity of the results to analysis choices} \label{app:sens}

Table~\ref{tab:sens} lists the tests of the analysis choices referred to in the text.

\begin{table}[htp!]
\caption{Sensitivity of the results to analysis choices \label{tab:sens}}
\centering
\scriptsize
\setlength{\tabcolsep}{1pt}
\begin{tabular*}{\textwidth}{@{\extracolsep{\fill}}lll@{}}
\hline\hline
\multicolumn{1}{c}{Test} & \multicolumn{1}{c}{Quantity} & \multicolumn{1}{c}{Result} \\
\hline
\multicolumn{3}{c}{\emph{Radial velocities} (reference $K_1=448.2\pm11.2\,\kms$)}\\
OpenWD-based template & $\Delta K_1$ & $-2.3\pm2.9\,\kms$ \\
No exposure smearing & $\Delta K_1$ & $-3.3\pm0.8\,\kms$ \\
Alternative windows and normalization & $\Delta K_1$ & $+5.4\pm6.9\,\kms$ \\
$\phi_0$ fixed at zero & $\Delta K_1$ & $-3.1\,\kms$ \\
Sinusoid fitted to per-exposure velocities & $\Delta K_1$ & $+4.6\,\kms$ \\
Without the three eclipse exposures & $\Delta K_1$ & $-5.6\,\kms$ \\
Roche-surface synthesis, center of mass minus measured & $K_{\rm cm}-K_1$ & $+0.3\,\kms$ (all); $+2.0$ to $+3.6\,\kms$ (no eclipse) \\
Blue and red arms combined & $\Delta K_1$ & $-4.7\,\kms$ \\
Red arm corrected for telluric absorption & $\Delta K_1$ (red arm) & $-6$ to $-11\,\kms$ \\
Balmer, \heii, \hei\ lines separately & $K_1$ & $446\pm11$, $455\pm20$, $426\pm13\,\kms$ \\
\hline
\multicolumn{3}{c}{\emph{Atmosphere}}\\
Surface gravity & $\vsini$ & $-8\,\kms$ per $+0.1$\,dex \\
Limb darkening of rotational profile, 0 to 0.5 & $\vsini$ & 270 to $282\,\kms$ \\
Roche-surface synthesis, spherical-profile fit & $\vsini/(2\pi R_{\rm vol}\sin i/P)$ & $1.033\pm0.012$ \\
Roche-surface synthesis, single-atmosphere fit & $\Delta\teff$; $\Delta\log(n_{\rm He}/n_{\rm H})$ & $-530$ to $-660$\,K; $-0.04$ to $-0.045$ \\
Fifteen choices of normalization and coadd & $\teff$; $\vsini$ & 48.9--50.8\,kK; 256--$293\,\kms$ \\
H, \hei, \heii\ windows separately & $\teff$; $\vsini$ & 48.0, 46.1, 45.0\,kK; 278, 331, $240\,\kms$ \\
\hline
\multicolumn{3}{c}{\emph{Light curve}, transit-level $G$ (reference $q=0.622$, $\chi^2=230.0$, coefficients fixed)}\\
Nine sets of limb- and gravity-darkening coefficients & $q$ & 0.59--0.72 ($\chi^2=228.8$--230.4) \\
$\log(n_{\rm He}/n_{\rm H})=-1$, $-0.5$, $+2$ & $q$ & 0.669, 0.623, 0.620 \\
Third light fixed to the neighbors ($G_{\rm BP}$, $G_{\rm RP}$) & $q$ & 0.652 ($\Delta\chi^2=+28.9$) \\
Third light free in all bands & $q$ & 0.507 ($\Delta\chi^2=-3.3$) \\
Disk temperature raised by 0.05--0.30\,dex & $q$ & 0.75--0.80 ($\Delta\chi^2=+8$ to $+18$) \\
Spot with free orientation & $q$ & 0.631 ($\Delta\chi^2=-21.4$) \\
Free beaming amplitude & $q$ & 0.612 ($\Delta\chi^2=-16.5$) \\
\hline
\multicolumn{3}{c}{\emph{Joint fit} (reference: adopted, $q=0.677$, $M_{\rm WD}=0.677\,\msun$; reweighted unless stated)}\\
Spectrum weight halved; doubled & $q$; $M_{\rm WD}$ & 0.681, 0.675; 0.680, $0.673\,\msun$ \\
$K_1$ corrected to the center of mass, $+0.3$ ($+2.0$ to $+3.6$)\,$\kms$ & $\Delta M_{\rm WD}$ & $+0.001$ ($+0.006$ to $+0.010$)\,$\msun$ \\
Transit-level $G$ instead of per-CCD (separate chains) & $q$; $M_{\rm WD}$; $M_{\rm sdO}$ & 0.657; 0.666; $0.439\,\msun$ \\
Common mode $0.47\%$, error scale 1.04 (separate chains) & $q$; $M_{\rm WD}$; $M_{\rm sdO}$ & 0.674; 0.683; $0.460\,\msun$ \\
Spherical rotational profile, transit-level $G$ (separate chains) & $q$; $M_{\rm WD}$ & 0.678; $0.691\,\msun$ (0.657; $0.666\,\msun$ Roche) \\
Light curve and $K_1$ only (separate chains) & $q$; $M_{\rm WD}$ & 0.680; $0.680\,\msun$ \\
Synthetic data, Roche profiles, noise-free (offset) & $q$; $M_{\rm WD}$; $M_{\rm sdO}$; $\teff$ & $+0.24$; $+0.22$; $+0.29$; $+0.04\sigma$ \\
\quad Five realizations with noise (mean offset) & $q$; $M_{\rm WD}$; $M_{\rm sdO}$; $\teff$ & $+0.71$; $+0.30$; $+0.54$; $+0.96\sigma$ \\
100 synthetic spectra, true geometry (mean offset) & $\teff$; $\log(n_{\rm He}/n_{\rm H})$ & $+0.07\pm0.11\sigma$; $+0.12\pm0.09\sigma$ \\
\hline
\multicolumn{3}{c}{\emph{Timing} (reference $\dot{P}=-3.07\pm0.35$; units of $10^{-12}\,\mathrm{s\,s^{-1}}$)}\\
Without \emph{TESS} & $\dot{P}$ & $-3.5\pm0.5$ \\
ATLAS times as stamped (no $+15$\,s) & $\dot{P}$ & $-2.61\pm0.84$ \\
Gaia timings from transit-level photometry & $\dot{P}$ & $-2.96\pm0.39$ \\
Gaia errors from $\Delta\chi^2=1$ only & $\dot{P}$ & $-3.31\pm0.34$ \\
\quad As above, diagonal per-CCD covariance & $\dot{P}$ & $-3.44\pm0.29$ \\
\hline
\multicolumn{3}{c}{\emph{Photometric radius} (reference $0.139^{+0.011}_{-0.010}\,\rsun$)}\\
$A_V$ from 1.2 to 1.6 & $R_{\rm sdO}$ & 0.129 to $0.153\,\rsun$ \\
\hline
\multicolumn{3}{c}{\emph{Galactic orbit} (reference $e=0.05$, $z_{\rm max}=0.34$\,kpc; medians)}\\
Potential of \citet{2015ApJS..216...29B} & $e$; $z_{\rm max}$ & 0.05; 0.34\,kpc \\
$\gamma=-30$, $+10\,\kms$ & $e$ & 0.09, 0.08 \\
\hline
\end{tabular*}
\begin{tablenotes}
\scriptsize
\tblcomments{Uncertainties on differences in $K_1$ are from a paired jackknife over exposures. The light curve tests are best fits to the transit-level photometry with the gravity-darkening coefficient fixed at its nominal value, and so their reference mass ratio differs from the marginalized value in Table~\ref{tab:params}. The joint-fit tests reweight the samples of the adopted posterior, except where separate chains are indicated.}
\end{tablenotes}
\end{table}

\section{Priors of the joint fit} \label{app:priors}

The Roche-surface line profiles are tabulated as a function of $q$, $i$, and the gravity-darkening coefficient. They include the occultation of the donor by a disk of fixed size, and are widened by a fixed 1.1\%, the difference we found between syntheses with a single atmosphere and with the local atmospheres (Section~\ref{subsec:atmosphere}). Marginalizing over the $\pm1.2\%$ calibration uncertainty of this widening moves the medians of $q$ and of both masses by less than $0.01\sigma$ and widens their intervals by less than 1\%. The limb-darkening coefficients of the light curve model are held at the TLUSTY values for the atmospheric parameters of the donor, as the intensity profile changes by less than 1\% over the posterior.

We sampled the posterior with \texttt{emcee} in three independent ensembles of 48 walkers, each run for 3000 steps, of which we discard the first 800. The integrated autocorrelation times of all parameters are 180--280 steps, the split-$\hat{R}$ statistic across the ensembles, each divided into two halves in time, is at most 1.012, and the medians of the three ensembles agree to 0.004 in $q$ and $0.005\,\msun$ in $M_{\rm WD}$.

\begin{table}[htp!]
\caption{Parameters and priors of the adopted joint fit \label{tab:priors}}
\centering
\scriptsize
\setlength{\tabcolsep}{1pt}
\begin{tabular*}{\textwidth}{@{\extracolsep{\fill}}lll@{}}
\hline\hline
\multicolumn{1}{c}{Parameter} & \multicolumn{1}{c}{Prior} & \multicolumn{1}{c}{Range or value} \\
\hline
\multicolumn{3}{c}{\emph{Free: light curve and geometry}}\\
Mass ratio $q=M_{\rm sdO}/M_{\rm WD}$ & uniform & 0.15--2.5 (0.45--0.95 in the kernel grid\tablenotemark{a}) \\
Inclination $i$ & uniform & $55^\circ$--$90^\circ$ ($74^\circ$--$85^\circ$ in the kernel grid\tablenotemark{a}) \\
Phase of conjunction relative to the ephemeris & uniform & $-0.03$ to $+0.03$ \\
Disk radius, in units of the distance from the white dwarf to $L_1$ & uniform & 0.15--0.98 \\
Half-height of the disk rim, $h/a$ & uniform & 0.002--0.20 \\
Temperature of the disk at its rim, $\log(T/{\rm K})$ & uniform & 3.0--4.9 \\
Absorption coefficient of the irradiated edge & uniform & 0--3 \\
Temperature of the white dwarf, $\log(T/{\rm K})$ & uniform & 4.0--5.2 \\
Gravity-darkening coefficient $\tau_G$ ($G_{\rm BP}$, $G_{\rm RP}$ scaled with it) & uniform & 0.19--0.27 \\
Semi-amplitude $K_1$ & Gaussian & $449\pm11.2\,\kms$ (within 380--$510\,\kms$) \\
\hline
\multicolumn{3}{c}{\emph{Free: spectrum}}\\
$\teff$ & uniform & 40{,}000--60{,}000\,K (TLUSTY grid) \\
$\log(n_{\rm He}/n_{\rm H})$ & uniform & $-1.0$ to $+0.5$ (TLUSTY grid) \\
Velocity offset of the spectrum & uniform & $-200$ to $+200\,\kms$ \\
Logarithm (natural) of the scale factor of the spectral uncertainties & uniform & $-3$ to $+3$ \\
\hline
\multicolumn{3}{c}{\emph{Solved for linearly}}\\
Flux scale of each band; normalization polynomials of the 21 spectral windows & & \nodata \\
\hline
\multicolumn{3}{c}{\emph{Derived from $q$, $i$, $K_1$, and $P$, with the limits they impose}}\\
$M_{\rm WD}$ & & $<1.44\,\msun$ (mass--radius relation) \\
$\logg$ of the donor & & 5.25--6.5 (TLUSTY grid) \\
\hline
\multicolumn{3}{c}{\emph{Fixed}}\\
Orbital ephemeris & & earlier solution ($\leq0.0004$ in phase from Eq.~\ref{eq:ephem}) \\
Limb darkening and Doppler beaming of the light curve & & model atmospheres, DR4 passbands \\
Exponents of the disk temperature and rim height with radius & & $-1.8$; 1.5 \\
Radius of the white dwarf & & mass--radius relation \\
Third light; bright spot & & none; none \\
Common-mode term of the per-CCD $G$ samples & & 0.35\% per transit \\
Uncertainty factors of $G_{\rm BP}$ and $G_{\rm RP}$ & & 2.18 and 3.25 \\
Disk occulting the donor in the line profiles & & radius 0.70 (as above); rim $0.008a$ \\
Widening of the line profiles & & 1.1\% \\
Donor & & Roche-lobe filling, synchronous \\
\hline
\end{tabular*}
\begin{tablenotes}
\scriptsize
\tblcomments{$L_1$ is the inner Lagrangian point.}
\tblnotetext{a}{Outside the grid of Roche-surface line-profile kernels, samples are rejected. The posterior lies well inside the grid (95\% intervals $q=0.60$--0.76 and $i=77\fdg5$--$80\fdg7$).}
\end{tablenotes}
\end{table}

\section{Gaia per-CCD photometry and timing details} \label{app:ccd}

We reject per-CCD samples with any of bits 2, 3, 4, and 7 of \texttt{ccd\_acq\_flags} or bits 1, 3, 4, 5, 6, and 8 of \texttt{phot\_ccd\_proc\_flags} set (multiple gates, problems with the window, attitude, or calibration, or exclusion from the DR4 mean photometry), then reject samples more than five median absolute deviations from the median of their transit, and keep transits with at least five samples. This removes one transit of \target\ entirely, as all nine of its samples are flagged and lie 4\% below the light curve, and leaves a second transit with fewer than five samples.

For the timing analysis of Section~\ref{sec:pdot}, we selected the number of harmonics of each template using the Bayesian information criterion. For each Gaia year, we fitted the template to all other years and measured the time shift of that fixed template. The samples of one transit are not independent, as in addition to their white noise, they share a common offset, with a standard deviation of approximately 0.5\% of the flux. We therefore evaluated the likelihood with a block covariance for each transit, consisting of the per-CCD uncertainties multiplied by a scale factor and this common-mode term, both fitted by maximum likelihood to the other years. The uncertainty of each Gaia timing is the larger of the $\Delta\chi^2=1$ half-width and the standard deviation of a bootstrap over the transits of that year. For \emph{TESS}, we adopted the $\Delta\chi^2=1$ half-width, and for ATLAS and ASAS-SN, the larger of that half-width and the standard deviation of a bootstrap over nights.

The correlation coefficients between the parameters of the quadratic ephemeris (Equation~\ref{eq:ephem}) are $+0.20$ ($T_0$, $P$), $-0.83$ ($T_0$, $\dot{P}$), and $-0.26$ ($P$, $\dot{P}$).

In the light curve model of Section~\ref{subsec:lightcurve}, the common offset has a standard deviation of 0.35\% of the flux, the excess scatter of the transit means about the model. We marginalize over it analytically. In $G_{\rm BP}$ and $G_{\rm RP}$, we reject three measurements in each band that deviate by more than five median absolute deviations from a smooth phase-folded curve. The transit flagged in $G$ is retained in these two bands.

\clearpage
\section{Unequal-minima candidates by class} \label{app:uneq}

\begin{figure*}[htp!]
\centering
\includegraphics[width=\textwidth]{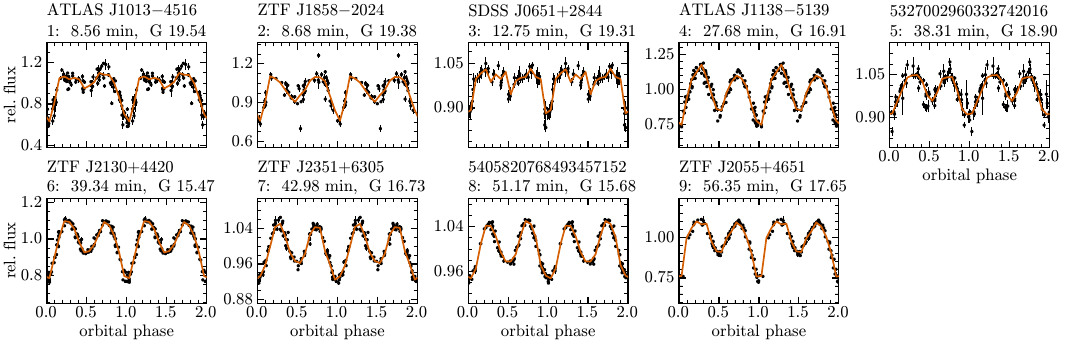}
\caption{Gaia DR4 $G$ light curves of the nine sources other than \target\ in the eclipsing/ellipsoidal class (Section~\ref{subsec:selection}), folded on $P_{\rm orb}$ with the deeper minimum at phase zero and repeated twice for clarity. Points are the individual cleaned transit fluxes, normalized to the median, with their uncertainties. The orange line, a guide to the eye, is the median in 16 phase bins per cycle. Above each panel are the Gaia DR4 \texttt{source\_id}, or the name for the seven known ultracompact binaries, followed by the number of the source in Table~\ref{tab:uneq}, $P_{\rm orb}$, and $G$. Panels are ordered by $P_{\rm orb}$.
\label{fig:uneqell}}
\end{figure*}

\begin{figure*}[htp!]
\centering
\includegraphics[width=\textwidth]{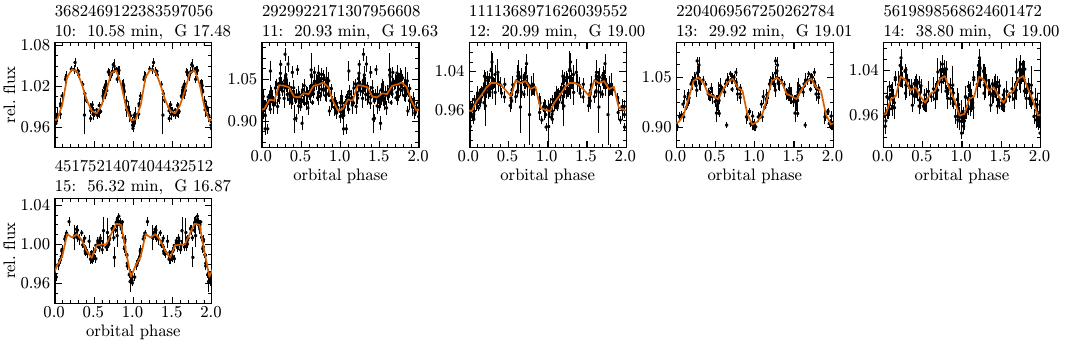}
\caption{As Figure~\ref{fig:uneqell}, for the six sources on or near the white dwarf sequence.
\label{fig:uneqrot}}
\end{figure*}

\begin{figure*}[p]
\centering
\includegraphics[width=\textwidth]{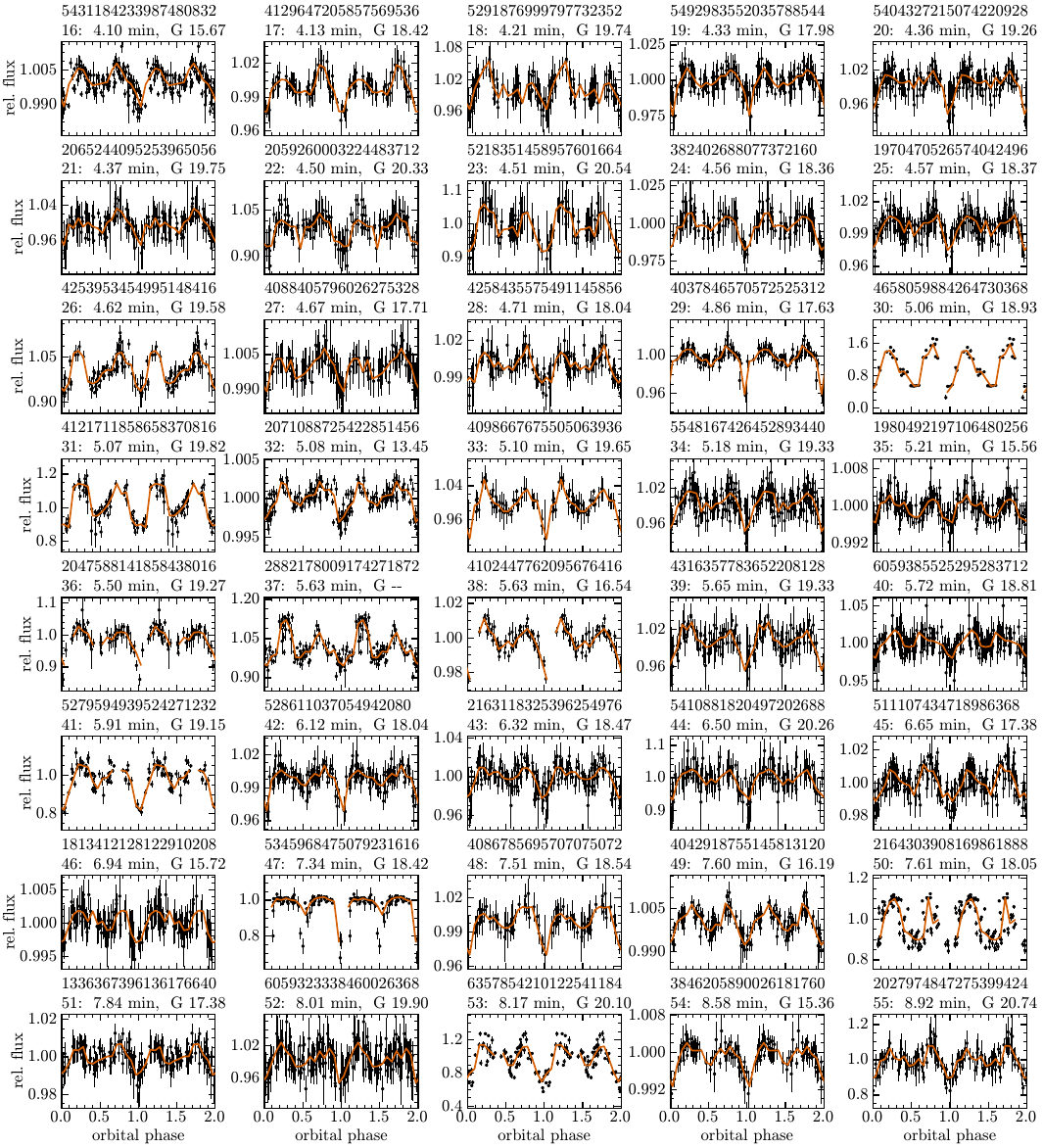}
\caption{As Figure~\ref{fig:uneqell}, for the 73 mostly red sources whose signals may not be real (sources 16--55; continued in the next figure). Three measurements in this figure and the next fall outside the plotted ranges.
\label{fig:uneqred}}
\end{figure*}

\begin{figure*}[p]
\centering
\includegraphics[width=\textwidth]{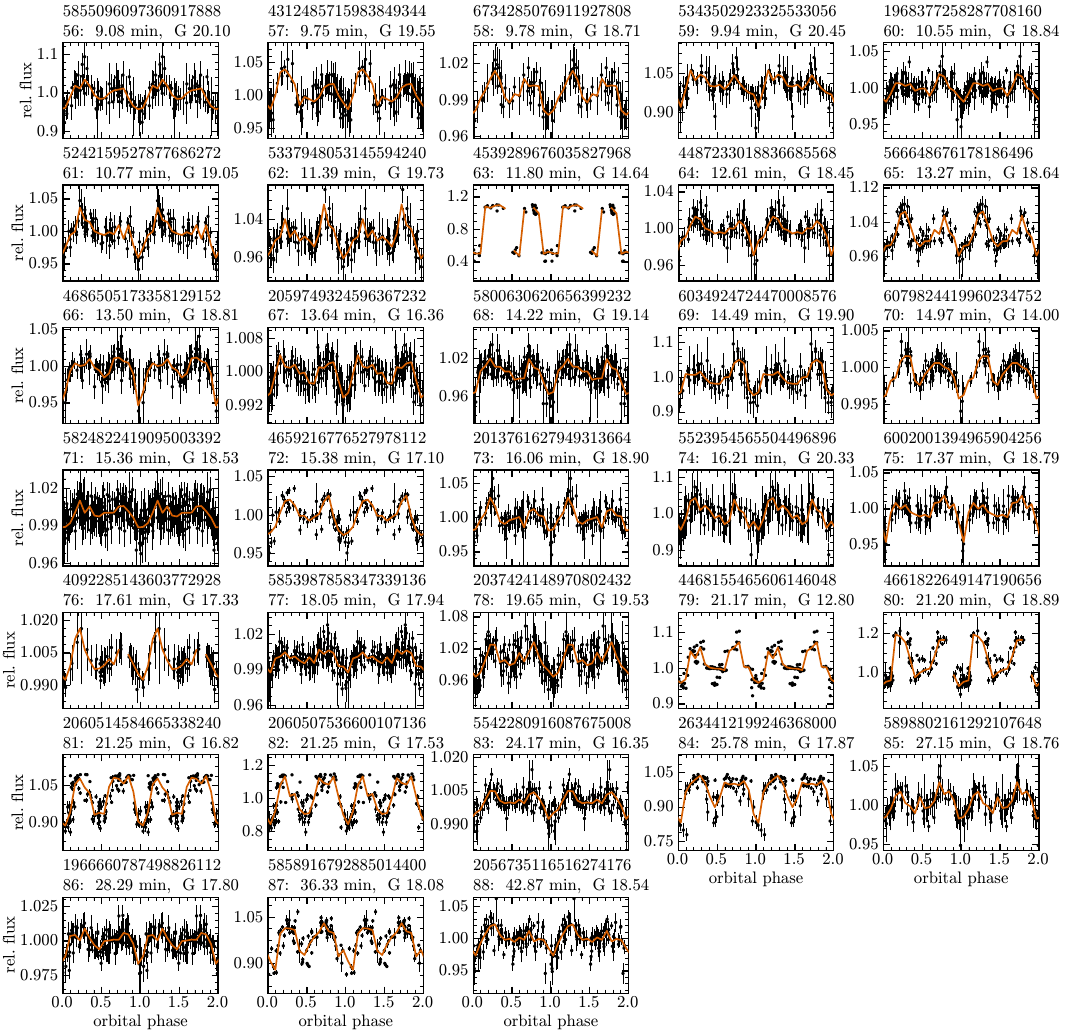}
\caption{Figure~\ref{fig:uneqred} (continued): sources 56--88.\label{fig:uneqredb}}
\end{figure*}

Figures~\ref{fig:uneqell}--\ref{fig:uneqredb} show the Gaia DR4 $G$ light curves of the 88 sources in the unequal-minima sample other than \target, one figure for each of the three visual classes of Section~\ref{subsec:selection}: eclipsing/ellipsoidal (nine sources), near the white dwarf sequence (six), and red, of uncertain reality (73). Table~\ref{tab:uneq} lists the sources, numbered as in the figures.

The unequal-minima test of Section~\ref{subsec:selection} refines the orbital frequency $f_{\rm orb}$ near half the search frequency, and computes two statistics. The first, $F_{\rm odd}$, is an $F$-test for the addition of the odd harmonics $f_{\rm orb}$ and $3f_{\rm orb}$ to a model containing only $2f_{\rm orb}$ and $4f_{\rm orb}$. The second, $z_{\rm oe}$, is the absolute difference between the mean fluxes within $\pm0.06$ in phase of the two minima, divided by its uncertainty as estimated from the scatter of the measurements in each window. The null distribution is constructed by shifting a random half of the orbital cycles by half a cycle and repeating the frequency refinement, which preserves the variability but erases any difference between alternate minima. A source enters tier~A if both statistics exceed the 99.9th percentile of the null for its number of transits, and tier~B if $F_{\rm odd}$ exceeds the 99.9th percentile and either $z_{\rm oe}$ exceeds the 99th or, where a minimum is sampled by only three or four measurements, the depth difference exceeds three times its uncertainty computed from the photometric errors.

Of the six sources near the white dwarf sequence, two are known isolated magnetic white dwarfs whose published rotation periods, 317.278\,s \citep{2020ApJ...894...19R} and approximately 0.48\,hr \citep{2025ApJ...990...25M}, equal or are close to our search periods of 5.29 and 28.2 minutes, so that their signals are most likely rotational and the unequal minima those of a double-humped spot modulation. The other four are white dwarf candidates of \citet{2021MNRAS.508.3877G} with no published variability. One of the six, Gaia DR4 3682469122383597056 (source 10 of Table~\ref{tab:uneq}), could plausibly be an ellipsoidal binary, as it sits slightly above the white dwarf track in the color--magnitude diagram, whereas the other five sit on or below it. The remaining 73 sources include all 44 of the 81 sources not on our list of known systems with orbital periods below 10 minutes. Of the 73, 71 have $G_{\rm BP}-G_{\rm RP}>0.5$, one has no measured color, and one is blue but lies in the field of the Large Magellanic Cloud and has a parallax consistent with zero. Fifty-one of them are in tier~B.

\begin{table}[htp!]
\caption{Candidate selection \label{tab:cuts}}
\centering
\footnotesize
\begin{tabular}{lr}
\hline\hline
\multicolumn{1}{c}{Cut} & \multicolumn{1}{c}{Sources remaining} \\
\hline
At least 20 clean $G$ transits (searched) & 1,638,453,466 \\
$P<30$\,min, $S\geq20$, $R_5\geq1.55$, phase-uniformity criterion & 531,684 \\
At least 30 clean transits & 506,334 \\
$S\geq30$ & 130,335 \\
Same peak with the preliminary and final alias masks & 127,393 \\
Peak not at the edge of the frequency grid & 122,447 \\
$R_5\geq1.9$ if inside an all-sky alias window & 13,730 \\
Light curve vetting at the refined frequency & 13,724 \\
\hline
Unequal alternate minima, tier A or B (Section~\ref{subsec:selection})$^{a}$ & 89 \\
\hline
\end{tabular}
\begin{tablenotes}
\tblnotetext{a}{Applied to the 289,320 candidates that pass the cuts above other than $S\geq30$ and the light curve vetting, so not a subset of the 13,724; 26 of the 89 are among them. These include supplementary candidates, added to retain faint known systems, with $G_{\rm BP}-G_{\rm RP}<0.5$ and $1.45\leq R_5<1.55$ whose light curves show excess variance (reduced $\chi^2\geq5$) and no slow trend between visits.}
\tblcomments{The all-sky alias windows are narrow frequency intervals in which candidates from at least three regions of the sky accumulate. There are 240, covering 53.5 cycles per day in total. Clean transits exclude those with an uncertainty greater than five times the median uncertainty of the source, and those brighter than the median flux by more than eight times a robust estimate of the scatter.}
\end{tablenotes}
\end{table}

\clearpage
\setlength{\LTcapwidth}{\textwidth}
{\scriptsize
\begin{longtable}{rlrrrrrc}
\caption{The unequal-minima sample other than \target, by visual class \label{tab:uneq}}\\
\hline
No. & Gaia DR4 \texttt{source\_id} (name) & R.A. & Decl. & $G$ & $G_{\rm BP}-G_{\rm RP}$ & $P_{\rm orb}$ & Tier \\
 & & (deg) & (deg) & (mag) & (mag) & (min) & \\
\hline
\endfirsthead
\multicolumn{8}{l}{Table~\ref{tab:uneq} (continued)}\\
\hline
No. & Gaia DR4 \texttt{source\_id} (name) & R.A. & Decl. & $G$ & $G_{\rm BP}-G_{\rm RP}$ & $P_{\rm orb}$ & Tier \\
 & & (deg) & (deg) & (mag) & (mag) & (min) & \\
\hline
\endhead
\hline
\endfoot
\hline
\endlastfoot
\multicolumn{8}{l}{\rule{0pt}{10pt}\textit{eclipsing/ellipsoidal}}\\
\rule{0pt}{8.5pt}1 & 5414242958825679488 (ATLAS J1013$-$4516) & 153.42697 & $-$45.28243 & 19.54 & $-$0.03 & 8.56 & A \\
\rule{0pt}{8.5pt}2 & 4085034074899981312 (ZTF J1858$-$2024) & 284.52480 & $-$20.41351 & 19.38 & 0.00 & 8.68 & B \\
\rule{0pt}{8.5pt}3 & 887586156003183744 (SDSS J0651+2844) & 102.88891 & +28.73981 & 19.31 & 0.06 & 12.75 & B \\
\rule{0pt}{8.5pt}4 & 5369709061413007360 (ATLAS J1138$-$5139) & 174.54544 & $-$51.66365 & 16.91 & 0.11 & 27.68 & A \\
\rule{0pt}{8.5pt}5 & 5327002960332742016 & 135.25308 & $-$48.21260 & 18.90 & 1.43 & 38.31 & B \\
\rule{0pt}{8.5pt}6 & 1970951356755394688 (ZTF J2130+4420) & 322.73629 & +44.34623 & 15.47 & $-$0.05 & 39.34 & A \\
\rule{0pt}{8.5pt}7 & 2016087511661985280 (ZTF J2351+6305) & 357.81413 & +63.09103 & 16.73 & 0.60 & 42.98 & A \\
\rule{0pt}{8.5pt}8 & 5405820768493457152 & 145.40449 & $-$51.24038 & 15.68 & 0.23 & 51.17 & A \\
\rule{0pt}{8.5pt}9 & 2163801981105229184 (ZTF J2055+4651) & 313.81657 & +46.85177 & 17.65 & 0.34 & 56.35 & A \\
\multicolumn{8}{l}{\rule{0pt}{10pt}\textit{near WD sequence}}\\
\rule{0pt}{8.5pt}10 & 3682469122383597056 & 193.12913 & $-$2.57178 & 17.48 & 0.41 & 10.58 & A \\
\rule{0pt}{8.5pt}11 & 2929922171307956608 & 109.47975 & $-$20.74123 & 19.63 & $-$0.03 & 20.93 & A \\
\rule{0pt}{8.5pt}12 & 1111368971626039552 & 109.78269 & +71.69047 & 19.00 & 0.37 & 20.99 & A \\
\rule{0pt}{8.5pt}13 & 2204069567250262784 & 329.18666 & +61.60926 & 19.01 & $-$0.36 & 29.92 & A \\
\rule{0pt}{8.5pt}14 & 5619898568624601472 & 111.18110 & $-$21.15650 & 19.00 & 0.36 & 38.80 & A \\
\rule{0pt}{8.5pt}15 & 4517521407404432512 & 283.07752 & +18.56556 & 16.87 & 0.30 & 56.32 & A \\
\multicolumn{8}{l}{\rule{0pt}{10pt}\textit{red, uncertain}}\\
\rule{0pt}{8.5pt}16 & 5431184233987480832 & 139.70101 & $-$36.88965 & 15.67 & 1.04 & 4.10 & A \\
\rule{0pt}{8.5pt}17 & 4129647205857569536 & 254.95443 & $-$17.94951 & 18.42 & 1.16 & 4.13 & A \\
\rule{0pt}{8.5pt}18 & 5291876999797732352 & 112.06327 & $-$62.47574 & 19.74 & 1.72 & 4.21 & B \\
\rule{0pt}{8.5pt}19 & 5492983552035788544 & 117.07573 & $-$50.55511 & 17.98 & 1.27 & 4.33 & B \\
\rule{0pt}{8.5pt}20 & 5404327215074220928 & 149.93770 & $-$54.01791 & 19.26 & 1.91 & 4.36 & B \\
\rule{0pt}{8.5pt}21 & 2065244095253965056 & 311.87081 & +40.29177 & 19.75 & 3.00 & 4.37 & B \\
\rule{0pt}{8.5pt}22 & 2059260003224483712 & 302.16313 & +36.82066 & 20.33 & 3.45 & 4.50 & B \\
\rule{0pt}{8.5pt}23 & 5218351458957601664 & 143.74432 & $-$72.32625 & 20.54 & 1.08 & 4.51 & B \\
\rule{0pt}{8.5pt}24 & 382402688077372160 & 8.13784 & +42.92950 & 18.36 & 1.09 & 4.56 & A \\
\rule{0pt}{8.5pt}25 & 1970470526574042496 & 321.41190 & +42.77316 & 18.37 & 1.24 & 4.57 & B \\
\rule{0pt}{8.5pt}26 & 4253953454995148416 & 283.12071 & $-$6.32780 & 19.58 & 1.22 & 4.62 & B \\
\rule{0pt}{8.5pt}27 & 4088405796026275328 & 286.31863 & $-$16.55087 & 17.71 & 1.05 & 4.67 & B \\
\rule{0pt}{8.5pt}28 & 4258435575491145856 & 280.58357 & $-$4.11493 & 18.04 & 2.29 & 4.71 & B \\
\rule{0pt}{8.5pt}29 & 4037846570572525312 & 271.56396 & $-$37.33650 & 17.63 & 1.01 & 4.86 & B \\
\rule{0pt}{8.5pt}30 & 4658059884264730368 & 81.74577 & $-$69.70499 & 18.93 & 0.73 & 5.06 & B \\
\rule{0pt}{8.5pt}31 & 4121711858658370816 & 261.96502 & $-$19.63613 & 19.82 & 1.83 & 5.07 & B \\
\rule{0pt}{8.5pt}32 & 2071088725422851456 & 307.20223 & +46.33739 & 13.45 & 1.34 & 5.08 & A \\
\rule{0pt}{8.5pt}33 & 4098667675505063936 & 280.51413 & $-$18.08008 & 19.65 & 1.49 & 5.10 & B \\
\rule{0pt}{8.5pt}34 & 5548167426452893440 & 123.18257 & $-$31.72693 & 19.33 & 1.64 & 5.18 & A \\
\rule{0pt}{8.5pt}35 & 1980492197106480256 & 326.83588 & +50.38401 & 15.56 & 1.16 & 5.21 & B \\
\rule{0pt}{8.5pt}36 & 2047588141858438016 & 296.74293 & +35.56929 & 19.27 & 0.87 & 5.50 & B \\
\rule{0pt}{8.5pt}37 & 2882178009174271872 & 0.10986 & +40.65705$^{a}$ & -- & -- & 5.63 & B \\
\rule{0pt}{8.5pt}38 & 4102447762095676416 & 284.37830 & $-$13.27553 & 16.54 & 1.33 & 5.63 & B \\
\rule{0pt}{8.5pt}39 & 4316357783652208128 & 293.08955 & +13.15173 & 19.33 & 1.94 & 5.65 & B \\
\rule{0pt}{8.5pt}40 & 6059385525295283712 & 184.62692 & $-$59.14059 & 18.81 & 1.76 & 5.72 & A \\
\rule{0pt}{8.5pt}41 & 5279594939524271232 & 95.48143 & $-$69.20329 & 19.15 & 0.69 & 5.91 & A \\
\rule{0pt}{8.5pt}42 & 528611037054942080 & 5.48529 & +66.55832 & 18.04 & 2.59 & 6.12 & B \\
\rule{0pt}{8.5pt}43 & 2163118325396254976 & 314.14872 & +45.29211 & 18.47 & 1.59 & 6.32 & B \\
\rule{0pt}{8.5pt}44 & 5410881820497202688 & 142.95659 & $-$46.70271 & 20.26 & 1.27 & 6.50 & A \\
\rule{0pt}{8.5pt}45 & 511107434718986368 & 19.84632 & +62.60667 & 17.38 & 2.09 & 6.65 & B \\
\rule{0pt}{8.5pt}46 & 1813412128122910208 & 314.54275 & +19.08516 & 15.72 & 1.08 & 6.94 & A \\
\rule{0pt}{8.5pt}47 & 5345968475079231616 & 171.66255 & $-$55.96035 & 18.42 & 1.44 & 7.34 & B \\
\rule{0pt}{8.5pt}48 & 4086785695707075072 & 283.78360 & $-$18.15662 & 18.54 & 0.96 & 7.51 & B \\
\rule{0pt}{8.5pt}49 & 4042918755145813120 & 270.05057 & $-$32.79070 & 16.19 & 2.08 & 7.60 & B \\
\rule{0pt}{8.5pt}50 & 2164303908169861888 & 317.75778 & +46.49972 & 18.05 & 1.97 & 7.61 & B \\
\rule{0pt}{8.5pt}51 & 1336367396136176640 & 263.35352 & +36.58790 & 17.38 & 1.28 & 7.84 & B \\
\rule{0pt}{8.5pt}52 & 6059323338460026368 & 185.26627 & $-$59.31520 & 19.90 & 1.37 & 8.01 & B \\
\rule{0pt}{8.5pt}53 & 6357854210122541184 & 338.24526 & $-$74.77635 & 20.10 & 0.57 & 8.17 & A \\
\rule{0pt}{8.5pt}54 & 3846205890026181760 & 146.07317 & +1.02023 & 15.36 & 1.20 & 8.58 & B \\
\rule{0pt}{8.5pt}55 & 2027974847275399424 & 296.88953 & +27.16687 & 20.74 & 3.27 & 8.92 & A \\
\rule{0pt}{8.5pt}56 & 5855096097360917888 & 183.26643 & $-$70.34121 & 20.10 & 1.48 & 9.08 & A \\
\rule{0pt}{8.5pt}57 & 4312485715983849344 & 286.21989 & +10.44610 & 19.55 & 2.69 & 9.75 & B \\
\rule{0pt}{8.5pt}58 & 6734285076911927808 & 277.69219 & $-$35.14655 & 18.71 & 1.07 & 9.78 & B \\
\rule{0pt}{8.5pt}59 & 5343502923325533056 & 172.99574 & $-$54.59182 & 20.45 & 1.51 & 9.94 & B \\
\rule{0pt}{8.5pt}60 & 1968377258287708160 & 316.89920 & +39.83674 & 18.84 & 1.72 & 10.55 & A \\
\rule{0pt}{8.5pt}61 & 5242159527877686272 & 162.37526 & $-$61.05046 & 19.05 & 1.61 & 10.77 & B \\
\rule{0pt}{8.5pt}62 & 5337948053145594240 & 165.33140 & $-$61.15520 & 19.73 & 1.78 & 11.39 & B \\
\rule{0pt}{8.5pt}63 & 4539289676035827968 & 281.87730 & +28.69449 & 14.64 & 1.01 & 11.80 & B \\
\rule{0pt}{8.5pt}64 & 4487233018836685568 & 262.78210 & +7.94233 & 18.45 & 1.00 & 12.61 & B \\
\rule{0pt}{8.5pt}65 & 566648676178186496 & 6.50345 & +81.11747 & 18.64 & 1.82 & 13.27 & B \\
\rule{0pt}{8.5pt}66 & 4686505173358129152 & 21.28831 & $-$73.00176 & 18.81 & 1.04 & 13.50 & A \\
\rule{0pt}{8.5pt}67 & 2059749324596367232 & 299.75153 & +36.41078 & 16.36 & 1.81 & 13.64 & B \\
\rule{0pt}{8.5pt}68 & 5800630620656399232 & 225.21964 & $-$66.63088 & 19.14 & 1.38 & 14.22 & A \\
\rule{0pt}{8.5pt}69 & 6034924724470008576 & 241.42475 & $-$34.83415 & 19.90 & 1.31 & 14.49 & B \\
\rule{0pt}{8.5pt}70 & 6079824419960234752 & 192.29919 & $-$48.88816 & 14.00 & 1.37 & 14.97 & B \\
\rule{0pt}{8.5pt}71 & 5824822419095003392 & 227.81173 & $-$65.34178 & 18.53 & 1.28 & 15.36 & A \\
\rule{0pt}{8.5pt}72 & 4659216776527978112 & 87.22084 & $-$67.70730 & 17.10 & $-$0.08 & 15.38 & A \\
\rule{0pt}{8.5pt}73 & 2013761627949313664 & 347.04628 & +59.61023 & 18.90 & 3.58 & 16.06 & B \\
\rule{0pt}{8.5pt}74 & 5523954565504496896 & 131.30578 & $-$43.87265 & 20.33 & 2.64 & 16.21 & A \\
\rule{0pt}{8.5pt}75 & 6002001394965904256 & 234.05411 & $-$41.62567 & 18.79 & 1.25 & 17.37 & B \\
\rule{0pt}{8.5pt}76 & 4092285143603772928 & 280.76083 & $-$19.35341 & 17.33 & 1.74 & 17.61 & B \\
\rule{0pt}{8.5pt}77 & 5853987858347339136 & 213.19525 & $-$63.05306 & 17.94 & 1.75 & 18.05 & B \\
\rule{0pt}{8.5pt}78 & 2037424148970802432 & 286.96358 & +28.10521 & 19.53 & 2.16 & 19.65 & B \\
\rule{0pt}{8.5pt}79 & 4468155465606146048 & 271.34280 & +1.53630 & 12.80 & 2.73 & 21.17 & A \\
\rule{0pt}{8.5pt}80 & 4661822649147190656 & 77.03173 & $-$67.31473 & 18.89 & 1.11 & 21.20 & A \\
\rule{0pt}{8.5pt}81 & 2060514584665338240 & 303.96693 & +36.78462 & 16.82 & 1.73 & 21.25 & B \\
\rule{0pt}{8.5pt}82 & 2060507536600107136 & 303.71614 & +36.61259 & 17.53 & 2.35 & 21.25 & B \\
\rule{0pt}{8.5pt}83 & 5542280916087675008 & 128.38743 & $-$36.62873 & 16.35 & 1.03 & 24.17 & A \\
\rule{0pt}{8.5pt}84 & 2634412199246368000 & 350.67152 & $-$3.45140 & 17.87 & 2.77 & 25.78 & B \\
\rule{0pt}{8.5pt}85 & 5898802161292107648 & 216.62761 & $-$51.55281 & 18.76 & 1.47 & 27.15 & B \\
\rule{0pt}{8.5pt}86 & 1966660787498826112 & 325.75308 & +42.43669 & 17.80 & 1.25 & 28.29 & A \\
\rule{0pt}{8.5pt}87 & 5858916792885014400 & 196.97548 & $-$65.27842 & 18.08 & 1.83 & 36.33 & B \\
\rule{0pt}{8.5pt}88 & 2056735116516274176 & 308.59212 & +36.28479 & 18.54 & 2.39 & 42.87 & B \\
\end{longtable}
}

{\scriptsize\noindent\textsc{Note}---Numbers refer to the panels of Figures~\ref{fig:uneqell}--\ref{fig:uneqredb}. Positions, $G$, and $G_{\rm BP}-G_{\rm RP}$ are the observed DR4 catalog values. $P_{\rm orb}$ and the tier are from the unequal-minima test of Section~\ref{subsec:selection}.\\
$^{a}$\,Not in the DR4 \texttt{gaia\_source} table; the position is the center of the level-12 HEALPix pixel encoded in the \texttt{source\_id}, accurate to about $0\farcm5$.\par}

\end{appendix}

\bibliographystyle{aasjournalv7}
\bibliography{sample701}

\onecolumngrid

\end{document}